\documentclass[journal]{IEEEtran}
\usepackage{amsmath,amssymb}
\usepackage{graphicx}
\usepackage{algorithmic}
\usepackage{textcomp}
\usepackage{xcolor}
\usepackage{upgreek}
\usepackage{cite}
\usepackage[labelsep=period]{caption}
\usepackage{subcaption}
\usepackage[colorlinks=true,citecolor=blue,linkcolor=blue,urlcolor=blue]{hyperref}

\renewcommand{\eqref}[1]{\hyperref[#1]{(\ref*{#1})}}
\newtheorem{theorem}{Theorem}
\newtheorem{corollary}{Corollary}
\newtheorem{proposition}{Proposition}
\begin{document}
	\title{Performance Analysis of Cooperative Integrated Sensing and Communication in Heterogeneous Networks with Mat\'{e}rn Cluster Deployment}
	\author{Zhangjie Peng, Zhaotian Liu, Cunhua Pan, \IEEEmembership{Senior Member, IEEE}, Ying Su, and Jiangzhou Wang, \IEEEmembership{Fellow, IEEE}
	
	\thanks{Zhangjie Peng, Zhaotian Liu, and Ying Su are with the College of Information, Mechanical and Electrical Engineering, Shanghai Normal University, Shanghai 200234, China (e-mail: pengzhangjie@shnu.edu.cn; 1000589757@smail.shnu.edu.cn; yingsu@shnu.edu.cn).}
	
	\thanks{Cunhua Pan is with the National Mobile Communications Research Laboratory, Southeast University, Nanjing 210096, China (e-mail: cpan@seu.edu.cn).}
	
	\thanks{Jiangzhou Wang is with the National Mobile Communications Research Laboratory, Southeast University, Nanjing 210096, China, and also with Purple Mountain Laboratories, Nanjing 211111, China (e-mail: j.z.wang@seu.edu.cn).}}
	\maketitle
	\begin{abstract}
		This paper investigates cooperative integrated sensing and communication (ISAC) in heterogeneous networks (HetNets). Macro base stations (MBSs) follow a homogeneous Poisson point process (HPPP), while small base stations (SBSs) follow a Mat\'{e}rn cluster process (MCP). A stochastic geometry-based framework is developed to characterize the average data rate and the radar information rate in both hotspot and non-hotspot regions. Approximate analytical expressions are derived by exploiting conditional distance distributions, probability generating functionals (PGFLs), and Laplace transforms (LTs), considering whether the cooperation disk lies inside the hotspot region or intersects the hotspot boundary. Second-order Taylor expansions are applied to distance-angle coupling terms to improve the computational efficiency of sensing analysis. Monte Carlo simulations validate the derived expressions and approximations. Numerical results show that under a fixed overall SBS density, a dispersed SBS deployment favors communication, whereas a concentrated deployment benefits sensing. Increasing the cooperation scale improves both communication and sensing performance with diminishing marginal gains that exhibit distinct spatial patterns: near-linear growth in bounded hotspot regions versus saturation in the unbounded non-hotspot region. Moreover, power allocation should be scenario-dependent: a low communication power allocation factor is preferable in hotspot regions, whereas a high factor is required in the non-hotspot region.
	\end{abstract}
	\section{Introduction}
	\IEEEPARstart{W}{ith} the advancement of sixth-generation (6G) mobile networks, ISAC has emerged as a core enabling technology, which supports high-rate data transmission and high-precision environmental sensing simultaneously by sharing spectrum resources, hardware and network infrastructure \cite{10012421}, \cite{9737357}, \cite{10979960}. Driven by surging mobile traffic and new services including autonomous driving, smart industry and environmental monitoring, network capacity is severely limited by spectrum scarcity and high deployment costs \cite{11358925}, \cite{8999605}. Unlike separate communication and radar hardware, ISAC unifies dual functions on one platform to improve resource utilization and expand wireless service coverage \cite{9540344}, \cite{10770127}. Recent research has evolved from single-node waveform design to network-wide cooperative sensing, attracting considerable interest in both academia and industry \cite{11105411}, \cite{11270002}.
	
	Network-level cooperative sensing has been shown to extend sensing capabilities beyond single-site ISAC through distributed cooperation \cite{11184506}. This paradigm naturally aligns with heterogeneous network architectures, where the inherent multi-tier and multi-node deployment provides a structural basis for such coordination. A typical heterogeneous deployment is the HetNet, consisting of MBSs and SBSs, which is adopted to enhance coverage and capacity \cite{5876496}. In particular, in practical scenarios such as shopping malls and office buildings, SBSs exhibit pronounced spatial clustering. In such clustered HetNets, coordinated multi-point (CoMP) techniques can be extended to the sensing domain \cite{10577579}. However, this clustering also creates distinct interference environments for hotspot and non-hotspot regions, leading to spatial heterogeneity for both cooperative communication and sensing. This motivates a unified analytical framework for characterizing cooperative communication and sensing performance in clustered HetNets.
	
	Stochastic geometry has become a widely used analytical tool for characterizing the performance of cellular networks. The authors of \cite{6524460} provided a comprehensive survey of stochastic geometry-based modeling, analysis, and design methods for multi-tier and cognitive cellular networks. A tractable analytical framework based on the Poisson point process (PPP) was developed in \cite{6042301} for evaluating coverage and rate in cellular networks. Building on this framework, \cite{6171996} extended the PPP-based model to K-tier HetNets and derived analytical expressions for coverage probability, average load, and average rate under open and closed access scenarios. To capture the spatial clustering of SBSs, \cite{8187697} proposed a 3GPP-inspired HetNet model based on the Poisson cluster process (PCP) and derived the downlink coverage probability under maximum signal-to-interference ratio (SIR) association using sum-product functionals. The authors of \cite{8723312} further developed a unified analytical framework for PCP-based HetNets under maximum-power association. In addition, \cite{7809177} introduced an enriched K-tier HetNet model to characterize user-centric small-cell deployment. Interference management was integrated into the PCP-based modeling and analysis of HetNets in \cite{9547787}. The work in \cite{8855839} investigated an intelligent association scheme in ultra-dense networks based on the Mat\'{e}rn cluster process (MCP). Regarding the spatial statistics of cluster processes, \cite{8368129} developed stochastic geometry-based models and performance analysis for single- and multi-cluster wireless networks. Spatial dependence in heterogeneous cellular networks was also studied in \cite{7110505}. In \cite{8108477}, user association for offloading was investigated in HetNets modeled by the MCP.
	
	Building on these stochastic geometry foundations, recent studies have extended network-level performance analysis to ISAC systems. For example,  \cite{10556618} analyzed the coverage and rate performance of ISAC networks, while \cite{10320397} investigated coverage and rate in wireless networks supporting joint communication and parameter estimation. The communication-sensing tradeoff in distributed ISAC networks was studied in \cite{10217179}, and \cite{10562219} considered resource allocation in large-scale joint sensing and communication networks. More recently, increasing attention has been devoted to cooperative ISAC. Reference \cite{10735119} investigated network-level interference management and BS coordination, highlighting the importance of cooperation in managing interference in large-scale ISAC networks. The authors in \cite{10769538} analyzed the performance of cooperative ISAC systems and established corresponding scaling laws, while \cite{11783218} studied user-centric cooperative ISAC networks using stochastic geometry, where multiple BSs jointly perform multi-static target detection and non-coherent joint transmission. Other related studies have examined the effects of antenna topologies \cite{11030947} and spatial-temporal network characteristics \cite{10412651} on ISAC network performance. The work in \cite{11264465} is particularly relevant to our work because it employs stochastic geometry to characterize cooperative communication and sensing performance. However, it does not account for spatially clustered SBS deployment in HetNets. Another relevant study is \cite{11098595}, which developed a stochastic geometry-based analytical framework for clustered ISAC networks by modeling active sensing targets (STs) around communication users (CUs) as a MCP, while assuming PPP-distributed BSs. Therefore, the clustering considered in \cite{11098595} captures the spatial correlation between CUs and active STs, rather than the hotspot-driven SBS clustering in HetNets.
	
	Despite these advances, several challenges remain. First, existing PPP-based ISAC studies generally assume spatially homogeneous BS deployments, and thus  cannot adequately characterize the impact of spatially clustered SBS deployments on communication and sensing performance in HetNets. Second, a unified framework for analyzing cooperative communication and sensing in HetNets with spatially clustered SBS deployments remains underexplored. Third, most existing studies treat the network uniformly without distinguishing hotspot and non-hotspot regions, which exhibit distinct deployment densities and interference structures. Consequently, existing studies cannot adequately characterize region-dependent communication-sensing tradeoffs or provide design guidelines for different scenarios.
	
	To address these limitations, this paper develops a stochastic geometry-based analytical framework for characterizing the communication and sensing performance of cooperative ISAC in HetNets. The main contributions of this paper are summarized as follows: 
	\begin{itemize}
		\item \textbf{Communication and sensing performance analysis:} We derive approximate analytical expressions for the average data rate and radar information rate in both hotspot and non-hotspot regions. The derivations exploit the conditional distance distributions of cooperating BSs, the PGFLs of the PPP and MCP, and the LTs of the desired signal and interference powers, considering geometric cases where the cooperation disk lies entirely within the hotspot region or intersects the hotspot boundary.
		\item \textbf{Tractable approximations for sensing performance:} To alleviate the computational burden associated with multidimensional integrals in radar information rate analysis, we apply second-order Taylor expansions to the distance-angle coupling terms to derive simplified expressions for both sensing scenarios. These approximations reduce computational time while preserving accuracy, as verified by the analytical results and Monte Carlo simulations.
		\item \textbf{Numerical validation and network design insights:} Numerical results validate the derived analytical expressions and approximations, and reveal several important performance trends. Under a fixed overall SBS density, a dispersed SBS deployment favors communication, whereas a concentrated deployment benefits sensing, highlighting the fundamental ISAC tradeoff induced by SBS spatial clustering. Increasing the cooperation scale enhances both communication and sensing performance with diminishing marginal gains. Moreover, the bounded hotspot radius sustains a near-linear performance improvement as the cooperation cluster expands, whereas the non-hotspot performance saturates. Power allocation should be scenario-dependent, with a relatively low communication power allocation factor favored in hotspot regions and a relatively high factor preferred in the non-hotspot region. 
	\end{itemize} 
	
	The remainder of this paper is organized as follows. Section \ref{sec:system model} introduces the system model, including the ISAC model, communication model, and sensing models. Section \ref{sec:communication} analyzes the communication performance in hotspot and non-hotspot regions. Section \ref{sec:sensing} analyzes the sensing performance in the two regions. Section \ref{sec:simulation results} presents simulation results and discussions. Finally, Section \ref{sec:conclusion} concludes the paper.
	
	\textit{Notation:} Throughout this paper, bold uppercase (lowercase) letters represent matrices (vectors). The inverse, transpose, and conjugate transpose of a complex matrix $\mathbf{X} \in \mathbb{C}^{M \times N}$ are denoted by $\mathbf{X}^{-1}$, $\mathbf{X}^{T}$, and $\mathbf{X}^{H}$, respectively. We use $\|\cdot\|$ and $|\cdot|$ to represent the Euclidean norm and absolute value, respectively. For a real variable $x$, the integral and factorial operations are denoted by $\int x dx$ and $x!$. The first and second derivatives of a function $f(x)$ with respect to $x$ are denoted by $f^{\prime}(x)$ and $f^{\prime\prime}(x)$, respectively. For a series of variables, $\sum_{i=1}^{N} x_i$ and $\prod_{i=1}^{N} y_i$ denote the sum and product, respectively. Let $\mathbb{E}[X]$, $\mathrm{Var}(X)$, and $\mathbb{P}(\cdot)$ denote the expectation and variance of a random variables $X$, and the probability of an event, respectively. $\mathcal{L}_X(s)=\mathbb{E}[e^{-sX}]$ denotes the LT of the random variable $X$. $X \sim \mathcal{CN}(\mu,\sigma^2)$, $X \sim \Gamma(k,\theta)$ and $X \sim \operatorname{Beta}(\alpha,\beta)$ indicate the circularly symmetric complex Gaussian (CSCG) distribution with mean $\mu$ and variance $\sigma^2$, the Gamma distribution with shape parameter $k$ and scale parameter $\theta$, and the Beta distribution with shape parameters $\alpha$ and $\beta$, respectively. $B(a,b)=\int_{0}^{1} t^{a-1}(1-t)^{b-1}dt$ and $B(x,a,b)=\int_{0}^{x} t^{a-1}(1-t)^{b-1}dt$ denote the Beta function and the incomplete Beta function, respectively. The Gauss hypergeometric function is denoted by ${}_2F_1(a,b;c;t)$. $\mathcal{B}(\mathbf{o},r)$ denotes the disk centered at $\mathbf{o}$ with radius $r$.
	\section{System Model}
	\label{sec:system model}
	\subsection{ISAC Model}
\begin{figure}[!t]
		\centering
		\includegraphics[width = 1\linewidth]{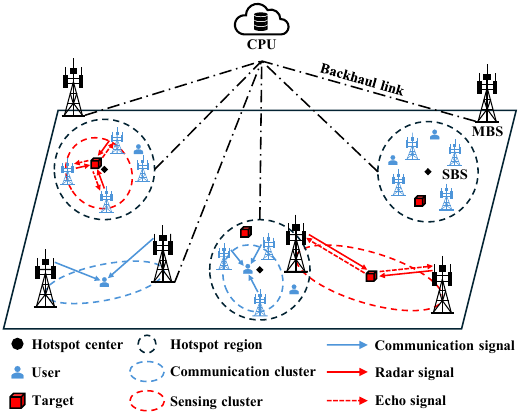}
		\caption{\protect\hspace{0.5em}Cooperative ISAC in HetNets.}
		\label{fig:system model}
	\end{figure}

	As shown in Fig. \ref{fig:system model}, a heterogeneous downlink ISAC network is considered, where MBSs provide wide-area coverage and SBSs enhance hotspot capacity. MBS locations follow a two-dimensional HPPP $\Phi_m$ with intensity $\lambda_m$ over the entire plane. Here, $\Phi_m = \{\mathbf{d}_i \in \mathbb{R}^2, \forall i \in \mathbb{N}^+\}$, where $\mathbf{d}_i$ denotes the location of the $i$-th MBS with respect to the origin, and $\| \mathbf{d}_i \|$ represents its Euclidean distance to the origin. SBSs are modeled by a MCP: hotspot centers (parent points) follow a HPPP $\Phi_h = \{\mathbf{d}_h \in \mathbb{R}^2, \forall h \in \mathbb{N}^+ \}$ with intensity $\lambda_h$, and SBSs (daughter points) are uniformly distributed within a disk of radius $R$ around each center. The number of SBSs in each hotspot, denoted by $N$, follows a Poisson distribution with mean $\mu$. The final MCP consists of the union of all daughter point processes $\Phi_{\mathbf{d}_h}$, denoted as $\Phi = \bigcup_{\mathbf{d}_h \in \Phi_h} \Phi_{\mathbf{d}_h}$, and its overall intensity is $\lambda = \lambda_h \mu$. Users and targets follow independent HPPPs $\Phi_u$ and $\Phi_t$ with intensities $\lambda_u$ and $\lambda_t$, respectively. Each MBS (SBS) is equipped with $M_{tm}$ ($M_{ts}$) transmit antennas and $M_{rm}$ ($M_{rs}$) receive antennas. The transmit power of MBSs and SBSs are $P_m$ and $P_s$, respectively. Each user has a single antenna.
	
	In the considered network, users and targets are cooperatively served by the $L$ and $Q$ nearest BSs, respectively. Since the number of SBSs per hotspot is a Poisson distribution with mean $\mu$, sufficient cooperating SBSs are not guaranteed. We therefore condition on the events $N \ge L$ and $N \ge Q$ to ensure cooperation feasibility, with the corresponding distance distributions normalized by the probabilities $\mathbb{P}(N \ge L)$ and $\mathbb{P}(N \ge Q)$ 
	\begin{equation}
		p_L=\mathbb{P}(N \ge L)=1-e^{-\mu}\sum_{n=0}^{L-1} \frac{\mu^n}{n!},
	\end{equation}
	\begin{equation}
		p_Q=\mathbb{P}(N \ge Q)=1-e^{-\mu}\sum_{n=0}^{Q-1} \frac{\mu^n}{n!}.
	\end{equation}
	
	All BSs are connected to a central processing unit (CPU) via ideal backhaul links to enable coordinated operations. Each MBS (SBS) transmits communication signals to its $K_m$ ($K_s$) users and a radar signal to its target. The communication and radar signals are assumed statistically independent. For notational convenience, we adopt a unified signal and beamforming model for both MBSs and SBSs in the following analysis. The transmitted signal of the $i$-th BS is written as
	\begin{equation}
		\mathbf{x}_i = \mathbf{W}_i \mathbf{s}_i,
	\end{equation}
	where $\mathbf{W}_i \in \mathbb{C}^{M_t \times (1 + K)}$ is the beamforming matrix. $\mathbf{s}_i \in \mathbb{C}^{(1 + K) \times 1}$ is the transmit signal vector of the $i$-th BS and $\mathbb{E}[\mathbf{s}_i \mathbf{s}_i^H] = \mathbf{I}_{(1 + K)}$. $\mathbf{W}_i$ and $\mathbf{s}_i$ are given by
	\begin{equation}
		\begin{split}
			\mathbf{W}_i = \bigg[ \sqrt{P^s} \mathbf{w}_i^s, \sqrt{\frac{P^c}{K}} \mathbf{w}_i^{c,1}, \cdots, \sqrt{\frac{P^c}{K}} \mathbf{w}_i^{c,K} \bigg],
		\end{split}
	\end{equation} 
	\begin{equation}
		\begin{split}
			\mathbf{s}_i = \big[ s_i^s, (\mathbf{s}_i^c)^T \big]^T = \big[ s_i^s, s_i^{c,1}, \cdots, s_i^{c,K} \big]^T,
		\end{split}
	\end{equation}
	where $P^s = (1-\alpha_c) P = \alpha_s P(P=P_m or P_s)$ and $P^c = \alpha_c P$ are the total sensing and communication transmit power, respectively. $\alpha_s$ and $\alpha_c$ are the power allocation factors for sensing and communication, respectively. $P^s$ and $\frac{P^c}{K}(K=K_m or K_s)$ are the sensing and communication transmit power allocated by the $i$-th BS to the target and each user, respectively. The normalized transmit beamforming vectors are denoted by $\mathbf{w}_i^s$ and $\mathbf{w}_i^{c,k}$, respectively, i.e., $\| \mathbf{w}_i^s \| = 1$ and $\| \mathbf{w}_i^{c,k} \| = 1$.   To make the analysis tractable, zero-forcing (ZF) beamforming is employed to suppress interference among different users, as well as interference between sensing and communication. The beamforming matrix of the $i$-th BS can be designed as
	\begin{equation}
		\tilde{\mathbf{W}}_i = \mathbf{H}_i^H (\mathbf{H}_i \mathbf{H}_i^H)^{-1},
	\end{equation}
	where $\tilde{\mathbf{W}}_i = \big[\tilde{\mathbf{w}}_i^s, \tilde{\mathbf{w}}_i^{c,1}, \cdots, \tilde{\mathbf{w}}_i^{c,K} \big]$, let $\mathbf{w}_i^s = \tilde{\mathbf{w}}_i^s / \|\tilde{\mathbf{w}}_i^s \|$ and $\mathbf{w}_i^{c,k} = \tilde{\mathbf{w}}_i^{c,k} / \|\tilde{\mathbf{w}}_i^{c,k} \|$. $\mathbf{H}_i \in \mathbb{C}^{(1 + K) \times M_t}$ denotes the joint channel matrix of the $i$-th BS. The joint channel matrix $\mathbf{H}_i$ is written as
	\begin{equation}
		\begin{split}
			\mathbf{H}_i = \Big[(\mathbf{a}^H(\psi_i))^T, (\mathbf{h}_{i,1}^H)^T, \cdots, (\mathbf{h}_{i,K}^H)^T \Big]^T,
		\end{split}
	\end{equation} 
	where $\mathbf{a}(\psi_i) \in \mathbb{C}^{M_t \times 1}$ represents the sensing channel from the $i$-th BS to the target, and $\mathbf{h}_{i,k} \in \mathbb{C}^{M_t \times 1}$ represents the communication channel between the $i$-th BS and the $k$-th user.
	\subsection{Communication Model}
	Hotspot regions are sparsely deployed with negligible overlap \cite{9547787}, \cite{8855839}, and the network is assumed interference-limited. Without loss of generality, the typical user (user 1) is located at the origin. The communication model is analyzed for both hotspot and non-hotspot cases.
	\subsubsection{Hotspot Region}
	When user 1 is located in a hotspot region, user 1 is served only by the $L$ nearest SBSs in this region. The set of serving SBSs is denoted by $\Phi_c$. $\Phi_o$ denotes the set of SBSs within the hotspot region containing user 1. The received signal at user 1 is expressed as
	\begin{equation}
		\begin{split}
			& y_{c,1} = \sum_{l=1}^L \| \mathbf{d}_l \|^{-\frac{\beta}{2}} \mathbf{h}_{l,1}^H \mathbf{x}_l 
			+ \sum_{s \in \Phi_o \setminus \Phi_c} \| \mathbf{d}_s \|^{-\frac{\beta}{2}} \mathbf{h}_{s,1}^H \mathbf{x}_s \\
			& + \sum_{s \in \Phi \setminus \Phi_o} \| \mathbf{d}_s \|^{-\frac{\beta}{2}} \mathbf{h}_{s,1}^H \mathbf{x}_s
			+ \sum_{m \in \Phi_m} \| \mathbf{d}_m \|^{-\frac{\beta}{2}} \mathbf{h}_{m,1}^H \mathbf{x}_m,
		\end{split}
	\end{equation}
	where $\beta > 2$ is the path loss exponent. $\| \mathbf{d}_l \|$ represents the Euclidean distance between the $l$-th SBS within the cooperative cluster and user 1. $\mathbf{h}_{l,1} \sim \mathcal{CN}(0,\mathbf{I}_{M_{ts}})$ denotes the corresponding channel vector between them.
	$\| \mathbf{d}_s \|$ represents the distance between the $s$-th interfering SBS outside the cooperative cluster and user 1.  The corresponding channel vector between them is $\mathbf{h}_{s,1} \sim \mathcal{CN}(0,\mathbf{I}_{M_{ts}})$. $\| \mathbf{d}_m \|$ is the distance between the $m$-th interfering MBS and user 1. $\mathbf{h}_{m,1} \sim \mathcal{CN}(0,\mathbf{I}_{M_{tm}})$ is the channel vector between them. The SIR of the received signal at user 1 is denoted as
	\begin{equation}
		SIR_{c,1} = \frac{S_{c,1}}{I_{c,1}^1 + I_{c,1}^2 + I_{c,1}^3},		
	\end{equation}
	where $S_{c,1} = \sum_{l=1}^L \frac{P_s^c}{K_s} g_l \| \mathbf{d}_l \|^{-\beta}$ is the desired signal power. $I_{c,1}^1 = \sum_{s \in \Phi_o \setminus \Phi_c} g_s \| \mathbf{d}_s \|^{-\beta}$ denotes the interference power from non-serving SBSs within the current hotspot region. $I_{c,1}^2 = \sum_{s \in \Phi \setminus \Phi_o} g_s \| \mathbf{d}_s \|^{-\beta}$ denotes the interference power from SBSs located in other hotspot regions. $I_{c,1}^3 = \sum_{m \in \Phi_m} g_m \| \mathbf{d}_m \|^{-\beta}$ denotes the interference power from all MBSs. $g_l = | \mathbf{h}_{l,1}^H \mathbf{w}_l^{c,1} |^2$ is the small-scale fading parameter of the desired signal power for the $l$-th serving SBS. $g_s = P_s^s g_s^s + \frac{P_s^c}{K_s} g_s^c = P_s^s | \mathbf{h}_{s,1}^H \mathbf{w}_s^s |^2 + \frac{P_s^c}{K_s} \sum_{k=1}^{K_s} | \mathbf{h}_{s,1}^H \mathbf{w}_s^{c,k} |^2$ represents the small-scale fading parameter for SBSs interference power. $g_m = P_m^s g_m^s + \frac{P_m^c}{K_m} g_m^c = P_m^s | \mathbf{h}_{m,1}^H \mathbf{w}_m^s |^2 + \frac{P_m^c}{K_m} \sum_{k=1}^{K_m} | \mathbf{h}_{m,1}^H \mathbf{w}_m^{c,k} |^2$ denotes the small-scale fading parameter for MBSs interference power.
	\subsubsection{Non-Hotspot Region}
	When user 1 is located in the non-hotspot region, user 1 is served only by the $L$ nearest MBSs. The set of serving MBSs is denoted by $\Phi_c$. The received signal at user 1 can be expressed as
	\begin{equation}
		\begin{split}
			y_{c,2} & = \sum_{l=1}^L \| \mathbf{d}_l \|^{-\frac{\beta}{2}} \mathbf{h}_{l,1}^H \mathbf{x}_l + \sum_{m \in \Phi_m \setminus \Phi_c} \| \mathbf{d}_m \|^{-\frac{\beta}{2}} \mathbf{h}_{m,1}^H \mathbf{x}_m \\
			& + \sum_{s \in \Phi} \| \mathbf{d}_s \|^{-\frac{\beta}{2}} \mathbf{h}_{s,1}^H \mathbf{x}_s.
		\end{split}
	\end{equation}
	The SIR of the received signal at user 1 is given by
	\begin{equation}
		SIR_{c,2} = \frac{S_{c,2}}{I_{c,2}^1 + I_{c,2}^2},
	\end{equation} 
	where $S_{c,2} = \sum_{l=1}^L \frac{P_m^c}{K_m} g_l \| \mathbf{d}_l \|^{-\beta}$ is the desired signal power. $I_{c,2}^1 = \sum_{m \in \Phi_m \setminus \Phi_c} g_m \| \mathbf{d}_m \|^{-\beta}$ represents the interference power from remaining non-serving MBSs. $I_{c,2}^2 = \sum_{s \in \Phi} g_s \| \mathbf{d}_s \|^{-\beta}$ represents the interference power from all SBSs. The average data rate of user 1 is defined as
	\begin{equation}
		R_c = \mathbb{E}[\log(1 + SIR_c)].
	\end{equation}
	\subsection{Sensing Model}
	Following a similar approach, the sensing model considers both regions, with the typical target at the origin.
	\subsubsection{Hotspot Region}
	When the typical target is located in a hotspot region, it is sensed only by the $Q$ nearest SBSs in this region. These SBSs form the sensing set $\Phi_s$. The nearest SBS in the sensing set to the target is denoted as SBS 1, which collects the echo signal reflected from the target. The interference from other cooperating sensing BSs to the nearest sensing BS is neglected, because it can be effectively mitigated using appropriate interference cancellation techniques \cite{10736660}. $\Phi_o$ denotes the set of SBSs within the hotspot region containing the target. The received signal at SBS 1 is expressed as
	\begin{equation}
		\begin{split}
			y_{s,1} & = \sum_{q=1}^Q \mathbf{v}(\psi_1) \sigma \| \mathbf{d}_1 \|^{-\frac{\beta}{2}} \mathbf{b}(\psi_1) \| \mathbf{d}_q \|^{-\frac{\beta}{2}} \mathbf{a}^H(\psi_q) \mathbf{x}_q \\
			& + \sum_{s \in \Phi_o \setminus \Phi_s} \mathbf{v}(\psi_1) \| \mathbf{d}_1-\mathbf{d}_s \|^{-\frac{\beta}{2}} \mathbf{H}_{1,s} \mathbf{x}_s \\
			& + \sum_{s \in \Phi \setminus \Phi_o} \mathbf{v}(\psi_1) \| \mathbf{d}_1-\mathbf{d}_s \|^{-\frac{\beta}{2}} \mathbf{H}_{1,s} \mathbf{x}_s \\
			& + \sum_{m \in \Phi_m} \mathbf{v}(\psi_1) \| \mathbf{d}_1-\mathbf{d}_m \|^{-\frac{\beta}{2}} \mathbf{H}_{1,m} \mathbf{x}_m,
		\end{split}
	\end{equation}
	where $\mathbf{v}(\psi_1) = \frac{1}{\sqrt{M_{rs}}} [1, \cdots, e^{j \pi (M_{rs}-1)\cos(\psi_1)}] \in \mathbb{C}^{1 \times M_{rs}}$ is the combining vector of SBS 1. $\sigma$ is the radar cross section (RCS) of the target. $\psi_1$ is the angle of arrival (AOA) of the echo signal at SBS 1. $\sigma$ and $\psi_1$ can be obtained from prior information. $\mathbf{a}^H(\psi_q) = [1, \cdots, e^{-j \pi (M_{ts}-1) \cos(\psi_q)}] \in \mathbb{C}^{1 \times M_{ts}}$ is the transmit steering vector. $\psi_q$ is the angle of departure (AOD) of the radar signal from the $q$-th SBS to the target. $\mathbf{b}(\psi_1) = [1, \cdots, e^{-j \pi (M_{rs}-1)\cos(\psi_1)}]^T \in \mathbb{C}^{M_{rs} \times 1}$ is the receive steering vector. $\| \mathbf{d}_1-\mathbf{d}_s \|$ denotes the distance between SBS 1 and the $s$-th interfering SBS. $\mathbf{H}_{1,s} \in \mathbb{C}^{M_{rs} \times M_{ts}}$ is the channel matrix between SBS 1 and the $s$-th interfering SBS, where the entries are independent and identically distributed (i.i.d.) complex Gaussian random variables with zero mean and unit variance. $\| \mathbf{d}_1-\mathbf{d}_m \|$ is the distance between SBS 1 and the $m$-th interfering MBS. $\mathbf{H}_{1,m} \in \mathbb{C}^{M_{rs} \times M_{tm}}$ denotes the corresponding channel matrix, where the entries are i.i.d. complex Gaussian random variables with zero mean and unit variance. The SIR of the received signal at SBS 1 is given by
	\begin{equation}
		SIR_{s,1}=\frac{S_{s,1}}{I_{s,1}^1 + I_{s,1}^2 + I_{s,1}^3},
	\end{equation}
	where $S_{s,1} = \sigma^2 M_{rs} \sum_{q=1}^Q P_s^s f_q \| \mathbf{d}_q \|^{-\beta}$ denotes the desired echo signal power. $I_{s,1}^1 = \| \mathbf{d}_1 \|^{\beta} \sum_{s \in \Phi_o \setminus \Phi_s} f_s \| \mathbf{d}_1-\mathbf{d}_s \|^{-\beta}$ denotes the interference power originating from non-sensing SBSs within the current hotspot region. $I_{s,1}^2 = \| \mathbf{d}_1 \|^{\beta} \sum_{s \in \Phi \setminus \Phi_o} f_s \| \mathbf{d}_1-\mathbf{d}_s \|^{-\beta}$ represents the interference power from SBSs located in other hotspot regions. $I_{s,1}^3 = \| \mathbf{d}_1 \|^{\beta} \sum_{m \in \Phi_m} f_m \| \mathbf{d}_1-\mathbf{d}_m \|^{-\beta}$ represents the interference power from all MBSs. $f_q = | \mathbf{a}^H(\psi_q) \mathbf{w}_q^s |^2$ is the small-scale fading parameter corresponding to the desired echo signal power for the $q$-th sensing SBS in the cooperative sensing cluster. $f_s = P_s^s f_s^s + \frac{P_s^c}{K_s} f_s^c = P_s^s | \mathbf{v}(\psi_1) \mathbf{H}_{1,s} \mathbf{w}_s^s |^2 + \frac{P_s^c}{K_s} \sum_{k=1}^{K_s} | \mathbf{v}(\psi_1) \mathbf{H}_{1,s} \mathbf{w}_s^{c,k} |^2$ represents the small-scale fading parameter associated with the interference power of SBSs. $f_m = P_m^s f_m^s + \frac{P_m^c}{K_m} f_m^c = P_m^s | \mathbf{v}(\psi_1) \mathbf{H}_{1,m} \mathbf{w}_m^s |^2 + \frac{P_m^c}{K_m} \sum_{k=1}^{K_m} | \mathbf{v}(\psi_1) \mathbf{H}_{1,m} \mathbf{w}_m^{c,k} |^2$ is the small-scale fading parameter of the interference power caused by MBSs.
	\subsubsection{Non-Hotspot Region}
	When the target is located in the non-hotspot region, it is sensed only by the $Q$ nearest MBSs. These MBSs form the sensing set $\Phi_s$. The echo signal reflected from the target is captured by the nearest MBS, denoted as MBS 1. The received signal at MBS 1 is denoted as
	\begin{equation}
		\begin{split}
			y_{s,2} & = \sum_{q=1}^Q \mathbf{v}(\psi_1) \sigma \| \mathbf{d}_1 \|^{-\frac{\beta}{2}} \mathbf{b}(\psi_1) \| \mathbf{d}_q \|^{-\frac{\beta}{2}} \mathbf{a}^H(\psi_q) \mathbf{x}_q \\
			& + \sum_{m \in \Phi_m \setminus \Phi_s} \mathbf{v}(\psi_1) \| \mathbf{d}_1-\mathbf{d}_m \|^{-\frac{\beta}{2}} \mathbf{H}_{1,m} \mathbf{x}_m \\
			& + \sum_{s \in \Phi} \mathbf{v}(\psi_1) \| \mathbf{d}_1-\mathbf{d}_s \|^{-\frac{\beta}{2}} \mathbf{H}_{1,s} \mathbf{x}_s.
		\end{split}
	\end{equation} 
	The SIR of the received signal at MBS 1 is given by 
	\begin{equation}
		SIR_{s,2} = \frac{S_{s,2}}{I_{s,2}^1 + I_{s,2}^2},
	\end{equation}
	where $S_{s,2} = \sigma^2 M_{rm} \sum_{q=1}^Q P_m^s f_q \| \mathbf{d}_q \|^{-\beta}$ is the desired echo signal power, $I_{s,2}^1 = \| \mathbf{d}_1 \|^{\beta} \sum_{m \in \Phi_m \setminus \Phi_s} f_m \| \mathbf{d}_1-\mathbf{d}_m \|^{-\beta}$ represents the interference power from remaining non-sensing MBSs and $I_{s,2}^2 = \| \mathbf{d}_1 \|^{\beta} \sum_{s \in \Phi} f_s \| \mathbf{d}_1-\mathbf{d}_s \|^{-\beta}$ represents the interference power from all SBSs.
	
	The echo signal provides information about the target. Existing studies \cite{4194775}, \cite{8579200} have shown that richer mutual information between the target impulse response and the received measurements leads to improved target parameter estimation accuracy. The radar information rate is adopted as the sensing performance metric \cite{10735119}, \cite{11264465}. The radar information rate is defined as follows
	\begin{equation}
		R_s = \mathbb{E}[\log(1 + SIR_s)].
	\end{equation}
	\section{Communication Performance Analysis}
	\label{sec:communication}
	In this section, we investigate the communication performance of the considered heterogeneous ISAC network in terms of the average data rate. Since the serving BS configurations and interference characteristics differ between hotspot and non-hotspot regions, we analyze the communication performance in these two scenarios separately. By leveraging stochastic geometry and the statistical properties of the received SIR, we derive approximate analytical expressions for the average data rate of the typical user located in hotspot and non-hotspot regions.
	\subsection{Hotspot Region}
	\label{sec:hotspot region communication}
	
	As stated in \cite{5407601}, for two independent random variables $X$ and $Y$, it holds that
	\begin{equation}
		\mathbb{E} \left[\log \left(1 + \frac{X}{Y} \right) \right] = \int_{0}^{\infty} \frac{1}{s} \left(1 - \mathbb{E} \left[e^{-sX} \right] \right) \mathbb{E} \left[e^{-sY} \right] ds.
	\end{equation}
	
	Following the approaches in \cite{10769538} and \cite{11264465}, we condition on the distance $r_h = \| \mathbf{d}_h \|$ from the typical user to the hotspot center and the distance $r_L = \| \mathbf{d}_L \|$ from the typical user to the $L$-th nearest SBS before calculating the average data rate. Conditioned on these distances, the conditional expectation can be expressed as
	\begin{equation}
		\begin{split}
			& \mathbb{E} \left[\log (1+ SIR_{c,1} ) \middle| r_h, r_L \right] \\
			& = \mathbb{E} \bigg[\log \bigg(1 + \frac{S_{c,1}}{I_{c,1}^1 + I_{c,1}^2 + I_{c,1}^3} \bigg) | r_h, r_L \bigg] \\
			& = \int_{0}^{\infty} \frac{1}{s} \left(1 - \mathbb{E} \big[e^{-sS_{c,1}} | r_h, r_L \big] \right) \mathbb{E} \big[e^{-sI_{c,1}^1} | r_h, r_L \big] \\ 
			& \times \mathbb{E} \big[e^{-sI_{c,1}^2} \big] \mathbb{E} \big[e^{-sI_{c,1}^3} \big] ds.
		\end{split}
	\end{equation}
	Therefore, the calculation of average data rate reduces to the computation of the corresponding conditional and unconditional LTs. Based on whether the disk of radius $r_L$ lies entirely inside or intersects the hotspot boundary, we consider two cases: $0 < r_L \leq R - r_h$ and $R - r_h < r_L \leq R + r_h$ \cite{8368129}, \cite{8023870}. The approximate analytical expression for the average data rate of a typical user located in a hotspot region is presented in the following theorem. 
	\begin{theorem}
		\label{thm:hotspot communication}
		The average data rate of a typical user located in a hotspot region can be approximated as
		\begin{equation}
			\label{equ-thm1:hotspot region rate}
			\begin{split}
				R_{c,1} & = \int_{0}^{\infty} \frac{1}{s} \int_{0}^{R} f(r_h) \int_{0}^{R+r_h} f\left(r_L \middle| r_h,N \ge L \right) \\
				& \times\left(1 - \mathcal{L}_{S_{c,1}} \left(s \middle| r_h,r_L \right) \right) \mathcal{L}_{I_{c,1}^1} \left(s \middle| r_h,r_L \right) \mathcal{L}_{I_{c,1}^2}(s) \\
				& \times \mathcal{L}_{I_{c,1}^3}(s) dr_L dr_h ds,
			\end{split}
		\end{equation}
	\end{theorem}
	where the conditional LT of the desired signal power is given by
	\begin{equation}
		\label{equ:thm1-1}
		\begin{split}
			& \mathcal{L}_{S_{c,1}} \left(s \middle| r_h,r_L \right) = \big(1+B_{sc} r_L^{-\beta} \big)^{-M_1} \\
			& \times \begin{cases}
				\mathcal{L}_{S_{c,1}^1} \left(s \middle| r_h,r_L \right), & 0 < r_L \leq R - r_h \\
				\mathcal{L}_{S_{c,1}^2} \left(s \middle| r_h,r_L \right), & R - r_h < r_L \leq R + r_h.	
			\end{cases}
		\end{split}
	\end{equation}
	
	For simplicity, we define $\mathcal{H}_1(t) = \frac{t^{a_1}}{a_1} {}_2F_1(a_1,b;a_1+1;t)$, $a_1 = M_1+\frac{2}{\beta}$ and $b=1+\frac{2}{\beta}$. Therefore, we obtain
	\begin{equation}
		\label{equ:thm1-2}
		\mathcal{L}_{S_{c,1}^1}\left(s \middle|r_h,r_L \right) = \left(\frac{2}{\beta r_L^2} B_{sc}^{\frac{2}{\beta}} \mathcal{H}_1(t_{Ls}) \right)^{L-1},
	\end{equation}
	\begin{equation}
		\label{equ:thm1-3}
		\begin{split}
			\mathcal{L}_{S_{c,1}^2}\left(s \middle|r_h,r_L \right) & = \bigg(\frac{B_{sc}^{\frac{2}{\beta}}}{\beta A(r_h,r_L)} \bigg(2\theta_0(r_h,r_L) \mathcal{H}_1(t_{Ls}) \\
			& + \int_{\theta_0(r_h,r_L)}^{2\pi-\theta_0(r_h,r_L)} \mathcal{H}_1(t_{mc}) d\theta \bigg) \bigg)^{L-1},
		\end{split}
	\end{equation}
	where the parameters are defined as follows: $M_1 = M_{ts}-K_s$, $B_{sc} = s \frac{P_s^c}{K_s}$, $t_{Ls} = \frac{1}{1+B_{sc} r_L^{-\beta}}$ and $t_{mc} = \frac{1}{1+B_{sc} r_{\max}^{-\beta}(r_h,\theta)}$. $r_{\max}(r_h,\theta)= r_h \cos(\theta)+\sqrt{R^2-r_h^2 \sin^2(\theta)}$ denotes the distance from the typical user to the hotspot boundary along the direction $\theta$. The critical angle and intersection area between the disk centered at the typical user with radius $r$ and the hotspot region are given by
	\begin{equation}
		\label{equ:thm1-4}
		\begin{split}
			& \theta_0(r_h,r) \\
			& = \begin{cases}
				\pi, & 0 < r \leq R - r_h \\
				\arccos\left(\frac{r^2+r_h^2-R^2}{2 r r_h} \right), & R - r_h < r \leq R + r_h,
			\end{cases}
		\end{split}
	\end{equation}
	\begin{equation}
		\label{equ:thm1-5}
		A(r_h,r) = \begin{cases}
			A_1(r_h,r), & 0 < r \leq R - r_h \\
			A_2(r_h,r), & R - r_h < r \leq R + r_h,
		\end{cases}
	\end{equation}
	where $A(r_h,r)$ can be expressed as $A_1(r_h,r) = \pi r^2$ and $A_2(r_h,r) = R^2 \arccos\big(\frac{R^2+r_h^2-r^2}{2 R r_h} \big) + r^2 \arccos\big(\frac{r^2+r_h^2-R^2}{2 r r_h} \big) - \frac{1}{2} \sqrt{[(R+r_h)^2-r^2][r^2-(R-r_h)^2]}$, respectively. The conditional LT of the interference power from non-serving SBSs within the current hotspot region is given by
	\begin{equation}
		\label{equ:thm1-6}
		\begin{split}
			& \mathcal{L}_{I_{c,1}^1}\left(s \middle|r_h,r_L \right) \\
			& = \begin{cases}
				\mathcal{L}_{I_{c,1}^{1,1}}\left(s \middle|r_h,r_L \right), & 0 < r_L \leq R - r_h \\
				\mathcal{L}_{I_{c,1}^{1,2}}\left(s \middle|r_h,r_L \right), & R - r_h < r_L \leq R + r_h,
			\end{cases}
		\end{split}
	\end{equation}
	\begin{equation}
		\label{equ:thm1-7}
		\mathcal{L}_{I_{c,1}^{1,1}}\left(s \middle|r_h,r_L \right) = \exp\left(-\frac{\lambda_s}{\beta} \int_{0}^{2\pi} \mathcal{G}_1(s,r_h,r_L,\theta) d\theta \right),
	\end{equation}
	\begin{equation}
		\label{equ:thm1-8}
		\begin{split}
			& \mathcal{L}_{I_{c,1}^{1,2}}\left(s \middle|r_h,r_L \right) \\
			& = \exp\bigg(-\frac{\lambda_s}{\beta} \int_{-\theta_0(r_h,r_L)}^{\theta_0(r_h,r_L)} \mathcal{G}_1(s,r_h,r_L,\theta)  d\theta \bigg),
		\end{split}
	\end{equation}
	where the auxiliary function is expressed as $\mathcal{G}_1(s,r_h,r_L,\theta)= C_{0c} A_{sc}^{\frac{2}{\beta}-1} \big[B\big(u_{m1},\frac{2}{\beta},1-\frac{2}{\beta} \big)-B\big(u_{L1},\frac{2}{\beta},1-\frac{2}{\beta} \big) \big] + \sum_{k=1}^{K_s} C_{kc} B_{sc}^{\frac{2}{\beta}-k} \big[B\big(v_{m1},\frac{2}{\beta},k-\frac{2}{\beta} \big) - B\big(v_{L1},\frac{2}{\beta},k-\frac{2}{\beta} \big) \big]$. The relevant parameters are expressed as follows: $\lambda_s=\frac{\mu}{\pi R^2}$, $A_{sc}=sP_s^s$, $C_{0c}=-\frac{(-A_{sc})^{K_s+1}}{(B_{sc}-A_{sc} )^{K_s}}$, $C_{kc}=-\sum_{j=0}^{K_s-k} \binom{K_s+1}{j} (-1)^{K_s-k-j} \frac{(-B_{sc})^{K_s+1-j}}{(A_{sc}-B_{sc})^{K_s-k-j+1}}$, $u_{m1}=\frac{r_{\max}^{\beta}(r_h,\theta)}{r_{\max}^{\beta}(r_h,\theta)+A_{sc}}$, $u_{L1}=\frac{r_L^{\beta}}{r_L^{\beta}+A_{sc}}$, $v_{m1}=\frac{r_{\max}^{\beta}(r_h,\theta)}{r_{\max}^{\beta}(r_h,\theta)+B_{sc}}$ and $v_{L1}=\frac{r_L^{\beta}}{r_L^{\beta}+B_{sc}}$. The LTs of the interference power from non-serving SBSs in other hotspot regions and from all MBSs are given by
	\begin{equation}
		\label{equ:thm1-9}
		\mathcal{L}_{I_{c,1}^2}(s) = \exp\left(-2 \pi \lambda_h \int_{R}^{\infty} \mathcal{G}_2(s,r) r dr \right),
	\end{equation}
	\begin{equation}
		\label{equ:thm1-10}
		\mathcal{L}_{I_{c,1}^3}(s) = \exp\left(-\frac{2 \pi \lambda_m}{\beta} \mathcal{G}_3(s) \right),
	\end{equation}
	where the  auxiliary functions are expressed as $\mathcal{G}_2(s,r)=1-\exp\big[-\mu\big(1-\frac{1}{(1+A_{sc} r^{-\beta} ) (1+B_{sc} r^{-\beta} )^{K_s}} \big) \big]$ and $\mathcal{G}_3(s)=D_{0c} A_{mc}^{\frac{2}{\beta}-1} B\big(\frac{2}{\beta},1-\frac{2}{\beta} \big)+\sum_{k=1}^{K_m} D_{kc} B_{mc}^{\frac{2}{\beta}-k} B\big(\frac{2}{\beta},k-\frac{2}{\beta} \big)$, respectively. The corresponding parameters are given below: $A_{mc}=sP_m^s$, $B_{mc}=s \frac{P_m^c}{K_m}$, $D_{0c}=-\frac{(-A_{mc})^{K_m+1}}{(B_{mc}-A_{mc})^{K_m}}$ and $D_{kc}=-\sum_{j=0}^{K_m-k} \binom{K_m+1}{j} (-1)^{K_m-k-j} \frac{(-B_{mc})^{K_m+1-j}}{(A_{mc}-B_{mc})^{K_m-k-j+1}}$. The probability density function (PDF) associated with the distance between the hotspot center and the typical user can be expressed as $f(r_h)=\frac{2 r_h}{R^2}$ \cite{8023870}. $f\left(r_L \middle|r_h,N \ge L \right)=\frac{(\lambda_s A(r_h,r_L) )^{L-1}}{p_L (L-1)!} \lambda_s A^{\prime}(r_h,r_L) \exp(-\lambda_s A(r_h,r_L) ) (L \ge 1)$ is the conditional PDF of the distance between the $L$-th serving SBS and the typical user. $A^{\prime}(r_h,r) \triangleq \frac{\partial A(r_h,r)}{\partial r}$ denotes the derivative of $A(r_h,r)$ with respect to $r$, with $r_h$ treated as a constant.
	
	\textit{Proof:} Please refer to Appendix \ref{app:proof 1}. 
	
	It can be observed that the average data rate expression in Theorem \ref{thm:hotspot communication} is relatively complicated, as it characterizes the general case of a typical user located in a hotspot region. To obtain a more tractable expression, we consider a special case where the typical user is located exactly at the hotspot center.
	\begin{corollary}
		\label{cor:hotspot center communication}
		When the typical user is located at the hotspot center, i.e., $r_h=0$, the average data rate can be approximated as
		\begin{equation}
			\label{equ-cor1:hotspot region rate}
			\begin{split}
				R_{c,1} & = \int_{0}^{\infty} \frac{1}{s} \int_{0}^{R} f\left(r_L \middle| N \ge L \right) \left(1-\mathcal{L}_{S_{c,1}}\left(s \middle|r_L \right) \right) \\
				& \times \mathcal{L}_{I_{c,1}^1}\left(s \middle|r_L \right) \mathcal{L}_{I_{c,1}^2}(s) \mathcal{L}_{I_{c,1}^3}(s) dr_L ds,
			\end{split}
		\end{equation}
	\end{corollary}
	where $\mathcal{L}_{I_{c,1}^2}(s)$ and $\mathcal{L}_{I_{c,1}^3}(s)$ remain unchanged, and we have 
	\begin{equation}
		\label{equ:cor1-1}
		\mathcal{L}_{S_{c,1}}\left(s \middle|r_L \right) = \frac{1}{\big(1+B_{sc} r_L^{-\beta} \big)^{M_1}} \bigg(\frac{2}{\beta r_L^2} B_{sc}^{\frac{2}{\beta}} \mathcal{H}_1(t_{Ls}) \bigg)^{L-1},
	\end{equation}
	\begin{equation}
		\label{equ:cor1-2}
		\mathcal{L}_{I_{c,1}^1}\left(s \middle|r_L \right) = \exp\bigg(-\frac{2 \mu}{\beta R^2} \mathcal{G}_4(s,r_L) \bigg),
	\end{equation}
	where the corresponding auxiliary function can be expressed as $\mathcal{G}_4(s,r_L) = C_{0c} A_{sc}^{\frac{2}{\beta}-1} \big[B\big(u_{R1},\frac{2}{\beta},1-\frac{2}{\beta} \big)-B\big(u_{L1},\frac{2}{\beta},1-\frac{2}{\beta} \big) \big]+\sum_{k=1}^{K_s} C_{kc} B_{sc}^{\frac{2}{\beta}-k} \big[B\big(v_{R1},\frac{2}{\beta},k-\frac{2}{\beta} \big)-B\big(v_{L1},\frac{2}{\beta},k-\frac{2}{\beta} \big) \big]$. The relevant parameters are expressed as follows: $u_{R1}=\frac{R^{\beta}}{R^{\beta}+A_{sc}}$ and $v_{R1}=\frac{R^{\beta}}{R^{\beta}+B_{sc}}$. $f\left(r_L \middle| N \ge L \right)=\frac{(\lambda_s \pi r_L^2)^{L-1}}{p_L (L-1)!} \lambda_s 2 \pi r_L \exp(-\lambda_s \pi r_L^2) (L \ge 1)$ is the PDF of the distance between the $L$-th serving SBS and the typical user.
	
	\textit{Proof:} Please refer to Appendix \ref{app:proof 2}.
	
	Corollary \ref{cor:hotspot center communication} shows that when the typical user is located at the hotspot center, the spatial symmetry of the hotspot eliminates the need to distinguish between the two geometric cases considered in Theorem \ref{thm:hotspot communication}. Consequently, the conditional LTs can be simplified, leading to a more tractable expression for the average data rate.
	\subsection{Non-Hotspot Region}
	\label{sec:non-hotspot region communication}
	We next consider a typical user located in the non-hotspot region, which is cooperatively served by MBSs instead of SBSs. Following a similar analytical approach, we derive an approximate analytical expression for the average data rate of the typical user, as presented in the following theorem.
	\begin{theorem}
		\label{thm:non-hotspot communication}
		The average data rate of a typical user located in the non-hotspot region can be approximated as
		\begin{equation}
			\label{equ-thm2:non-hotspot region rate}
			\begin{split}
				R_{c,2} & = \int_{0}^{\infty} \frac{1}{s} \int_{0}^{\infty} f(r_L) \left(1-\mathcal{L}_{S_{c,2}}\left(s \middle|r_L \right) \right) \mathcal{L}_{I_{c,2}^1}\left(s \middle|r_L \right) \\
				& \times \mathcal{L}_{I_{c,2}^2}(s) dr_L ds,
			\end{split}
		\end{equation}
	\end{theorem}
	where
	\begin{equation}
		\label{equ:thm2-1}
		\mathcal{L}_{S_{c,2}}\left(s \middle|r_L \right) = \frac{1}{\big(1+B_{mc} r_L^{-\beta} \big)^{M_2}} \bigg(\frac{2 B_{mc}^{\frac{2}{\beta}}}{\beta r_L^2} \mathcal{H}_2(t_{Lm}) \bigg)^{L-1},
	\end{equation}
	\begin{equation}
		\label{equ:thm2-2}
		\mathcal{L}_{I_{c,2}^1}\left(s \middle|r_L \right) = \exp\left(-\frac{2 \pi \lambda_m}{\beta} \mathcal{G}_5(s,r_L) \right),
	\end{equation}
	\begin{equation}
		\label{equ:thm2-3}
		\mathcal{L}_{I_{c,2}^2}(s) = \exp\left(-2 \pi \lambda_h \int_{R}^{\infty} \mathcal{G}_2(s,r) r dr \right),
	\end{equation}
	where $\mathcal{H}_2(t)=\frac{t^{a_2}}{a_2} {}_2F_1(a_2,b;a_2+1;t)$, $a_2=M_2+\frac{2}{\beta}$. The corresponding auxiliary function can be expressed as $\mathcal{G}_5(s,r_L)=D_{0c} A_{mc}^{\frac{2}{\beta}-1} \big[B\big(\frac{2}{\beta},1-\frac{2}{\beta} \big)-B\big(u_{L2},\frac{2}{\beta},1-\frac{2}{\beta} \big) \big]+\sum_{k=1}^{K_m} D_{kc} B_{mc}^{\frac{2}{\beta}-k} \big[B\big(\frac{2}{\beta},k-\frac{2}{\beta} \big)-B\big(v_{L2},\frac{2}{\beta},k-\frac{2}{\beta} \big) \big]$. The relevant parameters are expressed as follows: $M_2=M_{tm}-K_m$, $t_{Lm}=\frac{1}{1+B_{mc} r_L^{-\beta}}$, $u_{L2}=\frac{r_L^{\beta}}{r_L^{\beta}+A_{mc}}$ and $v_{L2}=\frac{r_L^{\beta}}{r_L^{\beta}+B_{mc}}$. $f(r_L )=\frac{(\lambda_m \pi r_L^2)^{L-1}}{(L-1)!} \lambda_m 2 \pi r_L \exp(-\lambda_m \pi r_L^2) (L \ge 1)$ denotes the PDF of the distance between the $L$-th serving MBS and the typical user.
	
	\textit{Proof:} Please refer to Appendix \ref{app:proof 3}. 
	
	Theorem \ref{thm:non-hotspot communication} characterizes the average data rate of a typical user in the non-hotspot region under cooperative MBSs communication. For completeness, we further consider a special case where the typical user is served only by its nearest MBS. The corresponding result is presented in the following corollary.
	\begin{corollary}
		\label{cor:non-hotspot single MBS communication}
		When the typical user in the non-hotspot region is only served by its nearest MBS, i.e., $L=1$, the average data rate can be approximated as
		\begin{equation}
			\label{equ-cor2:non-hotspot region rate}
			\begin{split}
				R_{c,2} & = \int_{0}^{\infty} \frac{1}{s} \int_{0}^{\infty} f(r_1) \left(1-\mathcal{L}_{S_{c,2}}\left(s \middle|r_1 \right) \right) \mathcal{L}_{I_{c,2}^1}\left(s \middle|r_1 \right) \\
				& \times \mathcal{L}_{I_{c,2}^2}(s) dr_1 ds,
			\end{split}
		\end{equation}
	\end{corollary}
	where $\mathcal{L}_{I_{c,2}^2}(s)$ remains unchanged, and we get
	\begin{equation}
		\label{equ:cor2-1}
		\mathcal{L}_{S_{c,2}}\left(s \middle|r_1 \right) = \frac{1}{\big(1+B_{mc} r_1^{-\beta} \big)^{M_2}},
	\end{equation}
	\begin{equation}
		\label{equ:cor2-2}
		\mathcal{L}_{I_{c,2}^1}\left(s \middle|r_1 \right) = \exp\bigg(-\frac{2 \pi \lambda_m}{\beta} \mathcal{G}_6(s,r_1) \bigg),
	\end{equation}
	where the corresponding auxiliary function can be expressed as $\mathcal{G}_6(s,r_1)=D_{0c} A_{mc}^{\frac{2}{\beta}-1} \big[B\big(\frac{2}{\beta},1-\frac{2}{\beta} \big)-B\big(u_1,\frac{2}{\beta},1-\frac{2}{\beta} \big) \big]+\sum_{k=1}^{K_m} D_{kc} B_{mc}^{\frac{2}{\beta}-k} \big[B\big(\frac{2}{\beta},k-\frac{2}{\beta} \big)-B\big(v_1,\frac{2}{\beta},k-\frac{2}{\beta} \big) \big]$. The relevant parameters are expressed as follows: $u_1=\frac{r_1^{\beta}}{r_1^{\beta}+A_{mc}}$ and $v_1=\frac{r_1^{\beta}}{r_1^{\beta}+B_{mc}}$. $f(r_1)=2 \pi \lambda_m r_1 \exp(-\lambda_m \pi r_1^2)$ is the PDF of the distance between the nearest serving MBS and the typical user.
	
	\textit{Proof:} Please refer to Appendix \ref{app:proof 4}.
	
	Corollary \ref{cor:non-hotspot single MBS communication} provides a simplified expression for the average data rate when the typical user is served by a single MBS, corresponding to the special case of $L=1$ in Theorem \ref{thm:non-hotspot communication}.
	\section{Sensing Performance Analysis}
	\label{sec:sensing}
	Having analyzed the communication performance in both hotspot and non-hotspot regions, we now investigate the sensing performance of the considered heterogeneous ISAC network. By leveraging stochastic geometry, we derive approximate analytical expressions for the radar information rate when the typical target is located in hotspot and non-hotspot regions, respectively.
	\subsection{Hotspot Region}
	\label{sec:hotspot region sensing}
	Following a similar approach to that used in communication performance analysis, we first condition on the distances $r_h=\| \mathbf{d}_h \|$, $r_1=\| \mathbf{d}_1 \|$, $r_Q=\| \mathbf{d}_Q \|$, as well as the angle $\theta_1$ specifying the angular position of the nearest sensing SBS. Here, $r_h$, $r_1$ and $r_Q$ denote the distances from the typical target to the hotspot center, the nearest sensing SBS and the $Q$-th nearest sensing SBS, respectively. By characterizing the statistical properties of the desired echo signal power and interference power using stochastic geometry and LTs, we derive an approximate analytical expression for the radar information rate, as presented in the following theorem.
	\begin{theorem}
		\label{thm:hotspot sensing}
		The radar information rate of a typical target located in a hotspot region can be approximated as
		\begin{equation}
			\label{equ-thm3:hotspot region rate}
			\begin{split}
				& R_{s,1} = \int_{0}^{\infty} \frac{1}{s} \int_{0}^{R} f(r_h) \int_{0}^{R+r_h} \int_{0}^{r_Q} \int_{-\theta_0(r_h,r_1)}^{\theta_0(r_h,r_1)} \\ 
				& f\left(\theta_1 \middle|r_h,r_1 \right) f\left(r_1,r_Q \middle|r_h,N \ge Q \right) \\
				& \times \left(1-\mathcal{L}_{S_{s,1}}\left(s \middle|r_h,r_1,r_Q \right) \right) \mathcal{L}_{I_{s,1}^1}\left(s \middle|r_h,r_1,r_Q,\theta_1 \right) \\
				& \times \mathcal{L}_{I_{s,1}^2}\left(s \middle|r_1,\theta_1 \right) \mathcal{L}_{I_{s,1}^3}\left(s \middle|r_1 \right) d\theta_1 dr_1 dr_Q dr_h ds,
			\end{split}
		\end{equation}
	\end{theorem}
	where the conditional LT of the desired echo signal power is given by
	\begin{equation}
		\label{equ:thm3-1} 
		\begin{split}
			& \mathcal{L}_{S_{s,1}}\left(s \middle|r_h,r_1,r_Q \right) = \big(1+E_s r_1^{-\beta} \big)^{-M_3} \big(1+E_s r_Q^{-\beta} \big)^{-M_3} \\
			& \times \begin{cases}
				{L}_{S_{s,1}^1}\left(s \middle|r_h,r_1,r_Q \right), & 0 < r_1 < r_Q \leq R - r_h \\
				{L}_{S_{s,1}^2}\left(s \middle|r_h,r_1,r_Q \right), & 0 < r_1 \leq R - r_h \\ 
				& < r_Q \leq R + r_h \\
				{L}_{S_{s,1}^3}\left(s \middle|r_h,r_1,r_Q \right), & R - r_h < r_1 < r_Q \leq R + r_h.
			\end{cases}
		\end{split}
	\end{equation}
	Specifically, the expressions for the three cases are given as follows
	\begin{equation}
		\label{equ:thm3-2}
		\begin{split}
			& \mathcal{L}_{S_{s,1}^1}\left(s \middle|r_h,r_1,r_Q \right) = \\ \bigg(\frac{2E_s^{\frac{2}{\beta}}}{\beta(r_Q^2-r_1^2)} 
			& \times (\mathcal{H}_3(t_{Qs})-\mathcal{H}_3(t_{1s})) \bigg)^{Q-2},
		\end{split}
	\end{equation}
	\begin{equation}
		\label{equ:thm3-3}
		\begin{split}
			& \mathcal{L}_{S_{s,1}^2}\left(s \middle|r_h,r_1,r_Q \right) = \bigg(\frac{E_s^{\frac{2}{\beta}}}{\beta(A(r_h,r_Q)-A(r_h,r_1))} \\
			& \times \bigg(2 \theta_0(r_h,r_Q) (\mathcal{H}_3(t_{Qs})-\mathcal{H}_3(t_{1s})) \\
			& + \int_{\theta_0(r_h,r_Q)}^{2\pi-\theta_0(r_h,r_Q)} (\mathcal{H}_3(t_{ms})-\mathcal{H}_3(t_{1s})) d\theta \bigg) \bigg)^{Q-2},
		\end{split}
	\end{equation}
	\begin{equation}
		\label{equ:thm3-4}
		\begin{split}
			&\mathcal{L}_{S_{s,1}^3}\left(s \middle|r_h,r_1,r_Q \right) = \bigg(\frac{E_s^{\frac{2}{\beta}}}{\beta(A(r_h,r_Q)-A(r_h,r_1))} \\ 
			& \times \bigg(2\theta_0(r_h,r_Q) (\mathcal{H}_3(t_{Qs})-\mathcal{H}_3(t_{1s})) \\
			& + \int_{-\theta_0(r_h,r_1)}^{-\theta_0(r_h,r_Q)} (\mathcal{H}_3(t_{ms})-\mathcal{H}_3(t_{1s})) d\theta \\
			& + \int_{\theta_0(r_h,r_Q)}^{\theta_0(r_h,r_1)} (\mathcal{H}_3(t_{ms})-\mathcal{H}_3(t_{1s})) d\theta \bigg) \bigg)^{Q-2},
		\end{split}
	\end{equation}
	where $\mathcal{H}_3(t)=\frac{t^{a_3}}{a_3} {}_2F_1(a_3,b;a_3+1;t)$, $a_3=M_3+\frac{2}{\beta}$. The relevant parameters can be expressed as follows: $M_3=\frac{(M_{ts}-K_s)(M_{ts}+1)}{K_s}$, $E_s= \frac{s\sigma^2 M_{rs} P_s^s K_s}{M_{ts}+1}$, $t_{1s}=\frac{1}{1+E_s r_1^{-\beta}}$, $t_{Qs}=\frac{1}{1+E_s r_Q^{-\beta}}$ and $t_{ms}=\frac{1}{1+E_s r_{\max}^{-\beta}(r_h,\theta)}$. The conditional LT of the interference power from non-sensing SBSs within the current hotspot region is given by
	\begin{equation}
		\label{equ:thm3-5}
		\begin{split}
			& \mathcal{L}_{I_{s,1}^1}\left(s \middle|r_h,r_1,r_Q,\theta_1 \right) \\
			& = \begin{cases}
				\mathcal{L}_{I_{s,1}^{1,1}}\left(s \middle|r_h,r_1,r_Q,\theta_1 \right), & 0 < r_Q \leq R - r_h \\
				\mathcal{L}_{I_{s,1}^{1,2}}\left(s \middle|r_h,r_1,r_Q,\theta_1 \right), & R - r_h < r_Q \leq R + r_h,
			\end{cases}
		\end{split}
	\end{equation}
	\begin{equation}
		\label{equ:thm3-6}
		\begin{split}
			& \mathcal{L}_{I_{s,1}^{1,1}}\left(s \middle|r_h,r_1,r_Q,\theta_1 \right) = \exp\bigg(-\lambda_s \int_{0}^{2 \pi} \int_{r_Q}^{r_{\max}(r_h,\theta )} \\
			& \mathcal{G}_7(s,r_h,r_1,r_Q,r,\theta,\theta_1) r dr d\theta \bigg),
		\end{split}
	\end{equation}
	\begin{equation}
		\label{equ:thm3-7}
		\begin{split}
			& \mathcal{L}_{I_{s,1}^{1,2}}\left(s \middle|r_h,r_1,r_Q,\theta_1 \right) = \exp\bigg(-\lambda_s \int_{-\theta_0(r_h,r_Q)}^{\theta_0(r_h,r_Q)} \int_{r_Q}^{r_{\max}(r_h,\theta)} \\
			& \mathcal{G}_7(s,r_h,r_1,r_Q,r,\theta,\theta_1) r dr d\theta \bigg),
		\end{split}
	\end{equation}
	where the corresponding auxiliary function can be written as $\mathcal{G}_7(s,r_h,r_1,r_Q,r,\theta,\theta_1)=1-\frac{1}{(1+A_{ss} d_s^{-\beta})(1+B_{ss} d_s^{-\beta})^{K_s}}$. The relevant parameters are expressed as follows: $A_{ss}=s r_1^{\beta} P_s^s$, $B_{ss}=s r_1^{\beta} \frac{P_s^c}{K_s}$ and $d_s=\sqrt{r^2+r_1^2-2 r r_1 \cos(\theta-\theta_1)}$. The conditional LTs of the interference power from non-sensing SBSs in other hotspot regions and from all MBSs are given by
	\begin{equation}
		\label{equ:thm3-8}
		\begin{split}
			& \mathcal{L}_{I_{s,1}^2}\left(s \middle|r_1,\theta_1 \right) \\
			& = \exp\left(-\lambda_h \int_{0}^{2 \pi} \int_{R}^{\infty} \mathcal{G}_8(s,r_1,r,\theta,\theta_1) r dr d\theta \right),
		\end{split}
	\end{equation}
	\begin{equation}
		\label{equ:thm3-9}
		\mathcal{L}_{I_{s,1}^3}\left(s \middle|r_1 \right) = \exp\left(-\frac{2 \pi \lambda_m}{\beta} \mathcal{G}_9(s,r_1) \right),
	\end{equation}
	where the auxiliary functions are given by $\mathcal{G}_8(s,r_1,r,\theta,\theta_1)=1-\exp\big[-\mu\big(1-\frac{1}{(1+A_{ss} d_s^{-\beta})(1+B_{ss} d_s^{-\beta})^{K_s}} \big) \big]$ and $\mathcal{G}_9(s,r_1)=D_{0s} A_{ms}^{\frac{2}{\beta}-1} B\big(\frac{2}{\beta},1-\frac{2}{\beta} \big)+\sum_{k=1}^{K_m} D_{ks} B_{ms}^{\frac{2}{\beta}-k} B\big(\frac{2}{\beta},k-\frac{2}{\beta} \big)$, respectively. The corresponding parameters are given below: $A_{ms}=s r_1^{\beta} P_m^s$, $B_{ms}=s r_1^{\beta} \frac{P_m^c}{K_m}$, $D_{0s}=-\frac{(-A_{ms})^{K_m+1}}{(B_{ms}-A_{ms})^{K_m}}$ and $D_{ks}=-\sum_{j=0}^{K_m-k} \binom{K_m+1}{j} (-1)^{K_m-k-j} \frac{(-B_{ms})^{K_m+1-j}}{(A_{ms}-B_{ms})^{K_m-k-j+1}}$. The conditional PDF of the angle $\theta_1$ is $f\left(\theta_1 \middle|r_h,r_1 \right)=\frac{1}{2 \theta_0(r_h,r_1)}$. The conditional joint PDF of the distances $r_1$ and $r_Q$ is given by $f\left(r_1,r_Q \middle|r_h,N \ge Q \right) = \lambda_s^2 2 \theta_0(r_h,r_1) r_1 2 \theta_0(r_h,r_Q) r_Q \times \frac{[\lambda_s (A(r_h,r_Q )-A(r_h,r_1))]^{Q-2}}{p_Q (Q-2)!} e^{-\lambda_s A(r_h,r_Q)} (Q \ge 2)$.
	
	\textit{Proof:} Please refer to Appendix \ref{app:proof 5}.
	
	Since Theorem \ref{thm:hotspot sensing} involves multiple nested integrals, we present a tractable expression in Proposition \ref{prop:hotspot sensing}.
	\begin{proposition}
		\label{prop:hotspot sensing}
		Under the proposed approximation, the radar information rate of a typical target located in a hotspot region can be approximated as
		\begin{equation}
			\label{equ-pro1:hotspot region rate}
			\begin{split}
				R_{s,1} & = \int_{0}^{\infty} \frac{1}{s} \int_{0}^{R} f(r_h) \int_{0}^{R+r_h} \int_{0}^{r_Q} f\left(r_1,r_Q \middle|r_h,N \ge Q \right) \\ 
				& \times \left(1-\mathcal{L}_{S_{s,1}}\left(s \middle|r_h,r_1,r_Q \right) \right) \mathcal{L}_{I_{s,1}^{1a}}\left(s \middle|r_h,r_1,r_Q \right) \\
				& \times \mathcal{L}_{I_{s,1}^{2a}}\left(s \middle|r_1 \right) \mathcal{L}_{I_{s,1}^3}\left(s \middle|r_1 \right) dr_1 dr_Q dr_h ds,
			\end{split}
		\end{equation}
	\end{proposition}
	where $\mathcal{L}_{S_{s,1}}\left(s \middle|r_h,r_1,r_Q \right)$ and $\mathcal{L}_{I_{s,1}^3}\left(s \middle|r_1 \right)$ remain unchanged. Hence, we get
	\begin{equation}
		\label{equ:pro1-1}
		\begin{split}
			& \mathcal{L}_{I_{s,1}^{1a}}\left(s \middle|r_h,r_1,r_Q \right) \\
			& = \begin{cases}
				\mathcal{L}_{I_{s,1}^{1a,1}}\left(s \middle|r_h,r_1,r_Q \right), & 0 < r_Q \leq R - r_h \\
				\mathcal{L}_{I_{s,1}^{1a,2}}\left(s \middle|r_h,r_1,r_Q \right), & R - r_h < r_Q \leq R + r_h,
			\end{cases}
		\end{split}
	\end{equation}
	where the expressions for the two cases are given as follows
	\begin{equation}
		\label{equ:pro1-2}
		\begin{split}
			& \mathcal{L}_{I_{s,1}^{1a,1}}\left(s \middle|r_h,r_1,r_Q \right) \\
			& = \exp\left(-\frac{\lambda_s}{\beta} \int_{0}^{2 \pi} \mathcal{G}_{10}(s,r_h,r_1,r_Q,\theta) d\theta \right),
		\end{split}
	\end{equation}
	\begin{equation}
		\label{equ:pro1-3}
		\begin{split}
			& \mathcal{L}_{I_{s,1}^{1a,2}}\left(s \middle|r_h,r_1,r_Q \right) \\
			& = \exp\bigg(-\frac{\lambda_s}{\beta} \int_{-\theta_0(r_h,r_Q)}^{\theta_0(r_h,r_Q)} \mathcal{G}_{10}(s,r_h,r_1,r_Q,\theta) d\theta \bigg),
		\end{split}
	\end{equation}
	where we define the auxiliary function $\mathcal{G}_{10}(s,r_h,r_1,r_Q,\theta)=C_{0s} A_{ss}^{\frac{2}{\beta}-1} \big[B\big(u_{m2},\frac{2}{\beta},1-\frac{2}{\beta} \big)-B\big(u_{Q1},\frac{2}{\beta},1-\frac{2}{\beta} \big) \big]+\sum_{k=1}^{K_s} C_{ks} B_{ss}^{\frac{2}{\beta}-k} \big[B\big(v_{m2},\frac{2}{\beta},k-\frac{2}{\beta} \big)-B\big(v_{Q1},\frac{2}{\beta},k-\frac{2}{\beta} \big) \big]$. The relevant parameters are expressed as follows: $u_{m2}=\frac{r_{\max}^{\beta}(r_h,\theta)}{r_{\max}^{\beta}(r_h,\theta)+A_{ss}}$, $u_{Q1}=\frac{r_Q^{\beta}}{r_Q^{\beta}+A_{ss}}$, $v_{m2}=\frac{r_{\max}^{\beta}(r_h,\theta)}{r_{\max}^{\beta}(r_h,\theta)+B_{ss}}$, $v_{Q1}=\frac{r_Q^{\beta}}{r_Q^{\beta}+B_{ss}}$, $C_{0s}=-\frac{(-A_{ss})^{K_s+1}}{(B_{ss}-A_{ss})^{K_s}}$ and $C_{ks}=-\sum_{j=0}^{K_s-k} \binom{K_s+1}{j} (-1)^{K_s-k-j} \frac{(-B_{ss})^{K_s+1-j}}{(A_{ss}-B_{ss})^{K_s-k-j+1}}$. The approximate conditional LT of the interference power from non-sensing SBSs in other hotspot regions is given by
	\begin{equation}
		\label{equ:pro1-4}
		\begin{split}
			& \mathcal{L}_{I_{s,1}^{2a}}\left(s \middle|r_1 \right) \\
			& = \exp\left(-\lambda_h \left(2 \pi \int_{R}^{\infty} g(r) r dr -\frac{\pi r_1^2 R}{2} g^{\prime}(R) \right) \right),
		\end{split}
	\end{equation}
	where the relevant auxiliary functions are expressed as follows: $g(r)=1-\exp\big[-\mu\big(1-\frac{1}{(1+A_{ss} r^{-\beta})(1+B_{ss} r^{-\beta})^{K_s}} \big) \big]$, $g^{\prime}(r)=-\mu \beta r^{-\beta-1} S h e^{-\mu(1-h)}$, $S=\frac{A_{ss}}{1+A_{ss} r^{-\beta}}+\frac{B_{ss}K_s}{1+B_{ss} r^{-\beta}}$ and $h=\frac{1}{(1+A_{ss} r^{-\beta})(1+B_{ss} r^{-\beta})^{K_s}}$.
	
	\textit{Proof:} Please refer to Appendix \ref{app:proof 6}. 
	
	Based on Proposition \ref{prop:hotspot sensing}, we further consider a special case where the typical target is located at the hotspot center. In this case, the spatial symmetry of the hotspot simplifies the geometric relationships, leading to a more tractable approximate expression for the radar information rate, as presented in the following corollary.
	\begin{corollary}
		\label{cor:hotspot center sensing} 
		When the typical target is located at the hotspot center, i.e., $r_h=0$, the radar information rate in Proposition \ref{prop:hotspot sensing} can be further approximated by exploiting the rotational symmetry of the hotspot and applying a second-order Taylor expansion
		\begin{equation}
			\label{equ-cor3:hotspot region rate}
			\begin{split}
				& R_{s,1} = \int_{0}^{\infty} \frac{1}{s} \int_{0}^{R} \int_{0}^{r_Q} f\left(r_1,r_Q \middle| N \ge Q \right) \\
				& \times \left(1-\mathcal{L}_{S_{s,1}}\left(s \middle|r_1,r_Q \right) \right) \mathcal{L}_{I_{s,1}^{1a}}\left(s \middle|r_1,r_Q \right) \\
				& \times \mathcal{L}_{I_{s,1}^{2a}}\left(s \middle|r_1 \right) \mathcal{L}_{I_{s,1}^3}\left(s \middle|r_1 \right) dr_1 dr_Q ds,
			\end{split}
		\end{equation}
	\end{corollary}
	where $\mathcal{L}_{I_{s,1}^{2a}}\left(s \middle|r_1 \right)$ and $\mathcal{L}_{I_{s,1}^3}\left(s \middle|r_1 \right)$ remain unchanged, and we derive
	\begin{equation}
		\label{equ:cor3-1}
		\begin{split}
			& \mathcal{L}_{S_{s,1}}\left(s \middle|r_1,r_Q \right) = \big(1+E_s r_1^{-\beta} \big)^{-M_3} \big(1+E_s r_Q^{-\beta} \big)^{-M_3} \\
			& \times \bigg(\frac{2 E_s^{\frac{2}{\beta}}}{\beta\big(r_Q^2-r_1^2 \big)} (\mathcal{H}_3(t_{Qs})- \mathcal{H}_3(t_{1s})) \bigg)^{Q-2},
		\end{split}
	\end{equation}
	\begin{equation}
		\label{equ:cor3-2}
		\begin{split}
			\mathcal{L}_{I_{s,1}^{1a}}\left(s \middle|r_1,r_Q \right) & = \exp\bigg(-\lambda_s \bigg(\frac{2 \pi}{\beta} \mathcal{G}_{11}(s,r_1,r_Q) \\
			& +\frac{\pi r_1^2}{2} [R g_s^{\prime}(R)-r_Q g_s^{\prime}(r_Q)] \bigg) \bigg),
		\end{split}
	\end{equation}
	where the corresponding auxiliary functions can be expressed as follows: $\mathcal{G}_{11}(s,r_1,r_Q)=C_{0s} A_{ss}^{\frac{2}{\beta}-1} \big[B\big(u_{R2},\frac{2}{\beta},1-\frac{2}{\beta} \big)-B\big(u_{Q1},\frac{2}{\beta},1-\frac{2}{\beta} \big) \big]+\sum_{k=1}^{K_s} C_{ks} B_{ss}^{\frac{2}{\beta}-k} \big[B\big(v_{R2},\frac{2}{\beta},k-\frac{2}{\beta} \big)-B\big(v_{Q1},\frac{2}{\beta},k-\frac{2}{\beta} \big) \big]$, $g_s(r )=1-\frac{1}{(1+A_{ss}r^{-\beta})(1+B_{ss} r^{-\beta})^{K_s}}$ and $g_s^{\prime}(r)=-\beta r^{-\beta-1} \frac{S}{h_s}$. The relevant parameters are expressed as follows: $u_{R2}=\frac{R^{\beta}}{R^{\beta}+A_{ss}}$, $v_{R2}=\frac{R^{\beta}}{R^{\beta}+B_{ss}}$ and $h_s=(1+A_{ss} r^{-\beta} )(1+B_{ss} r^{-\beta})^{K_s}$. $f\left(r_1,r_Q \middle| N \ge Q \right)=\lambda_s^2 2 \pi r_1 2 \pi r_Q \frac{[\lambda_s(\pi r_Q^2-\pi r_1^2)]^{Q-2}}{p_Q (Q-2)!} \exp(-\lambda_s \pi r_Q^2) (Q \ge 2)$ is the joint PDF of the distances $r_1$ and $r_Q$.
	
	\textit{Proof:} Please refer to Appendix \ref{app:proof 7}.
	
	\begin{figure*}[t]
		\centering
		\begin{subfigure}[t]{0.48\textwidth}
			\centering
			\includegraphics[width = 0.8\linewidth]{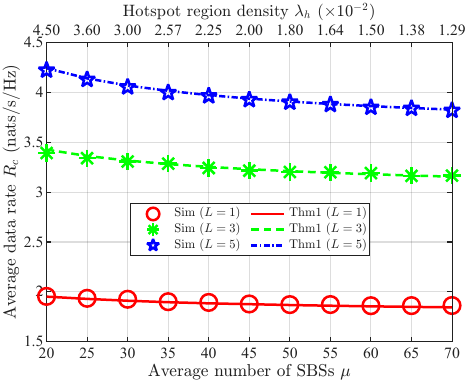}
			\label{fig:hotspot_region_user_mu_lambda_h}
		\end{subfigure}
		\hfill
		\begin{subfigure}[t]{0.48\textwidth}
			\centering
			\includegraphics[width = 0.8\linewidth]{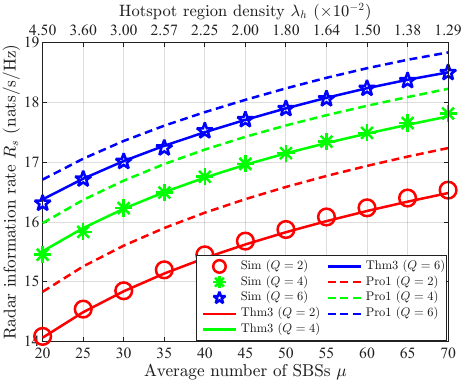}
			\label{fig:hotspot_region_target_mu_lambda_h_ex}
		\end{subfigure}
		\caption{\protect\hspace{0.5em}Performance of hotspot users and targets under fixed overall SBS density ($\lambda=\lambda_h \mu$). (a) Average data rate of hotspot users versus $\mu$ for different $L$. (b) Radar information rate of hotspot targets versus $\mu$ for different $Q$.}
		\label{fig:hotspot_region_mu_lambda_combined}
	\end{figure*}
	\begin{figure*}[t]
		\centering
		\begin{subfigure}[t]{0.48\textwidth}
			\centering
			\includegraphics[width = 0.8\linewidth]{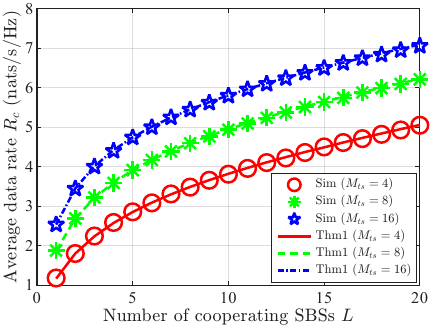}
			\label{fig:hotspot_region_user_L}
		\end{subfigure}
		\hfill
		\begin{subfigure}[t]{0.48\textwidth}
			\centering
			\includegraphics[width = 0.8\linewidth]{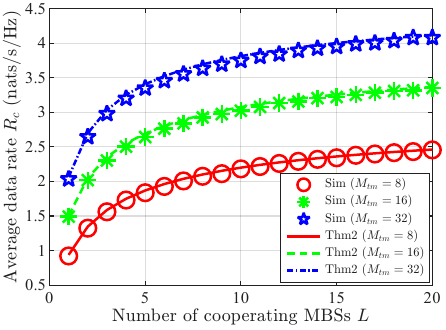}
			\label{fig:non_hotspot_region_user_L}
		\end{subfigure}
		\caption{\protect\hspace{0.5em}Communication performance versus the number of cooperating BSs $L$. (a) Average data rate of hotspot users for different $M_{ts}$. (b) Average data rate of non-hotspot users for different $M_{tm}$.}
		\label{fig:hotspot_non_hotspot_region_L_combined}
	\end{figure*}
	\begin{figure*}[t]
		\centering
		\begin{subfigure}[t]{0.48\textwidth}
			\centering
			\includegraphics[width = 0.8\linewidth]{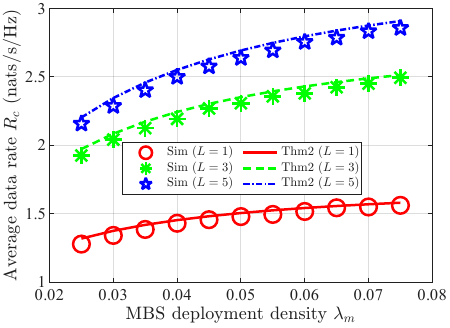}
			\label{fig:non_hotspot_region_user_lambda_m}
		\end{subfigure}
		\hfill
		\begin{subfigure}[t]{0.48\textwidth}
			\centering
			\includegraphics[width = 0.8\linewidth]{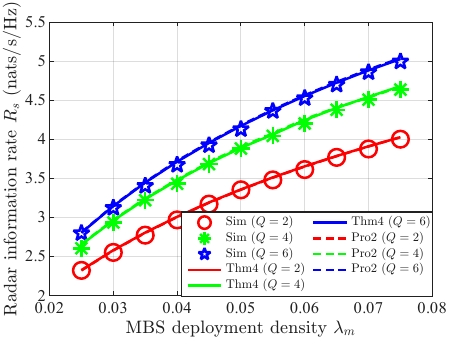}
			\label{fig:non_hotspot_region_target_lambda_m_ex}
		\end{subfigure}
		\caption{\protect\hspace{0.5em}Performance of non-hotspot users and targets versus MBS deployment density $\lambda_m$. (a) Average data rate of non-hotspot users for different $L$. (b) Radar information rate of non-hotspot targets for different $Q$.}
		\label{fig:non_hotspot_region_lambda_m_combined}
	\end{figure*}
	\begin{figure*}[t]
		\centering
		\begin{subfigure}[t]{0.48\textwidth}
			\centering
			\includegraphics[width = 0.8\linewidth]{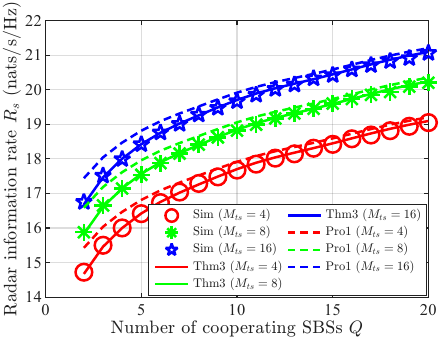}
			\label{fig:hotspot_region_target_Q_ex}
		\end{subfigure}
		\hfill
		\begin{subfigure}[t]{0.48\textwidth}
			\centering
			\includegraphics[width = 0.8\linewidth]{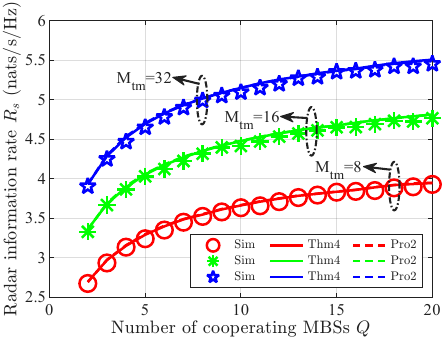}
			\label{fig:non_hotspot_region_target_Q_ex}
		\end{subfigure}
		\caption{\protect\hspace{0.5em}Sensing performance versus the number of cooperating BSs $Q$. (a) Radar information rate of hotspot targets for different $M_{ts}$. (b) Radar information rate of non-hotspot targets for different $M_{tm}$.}
		\label{fig:hotspot_non_hotspot_region_Q_combined}
	\end{figure*}
	\begin{figure*}[t]
		\centering
		\begin{subfigure}[t]{0.48\textwidth}
			\centering
			\includegraphics[width = 0.8\linewidth]{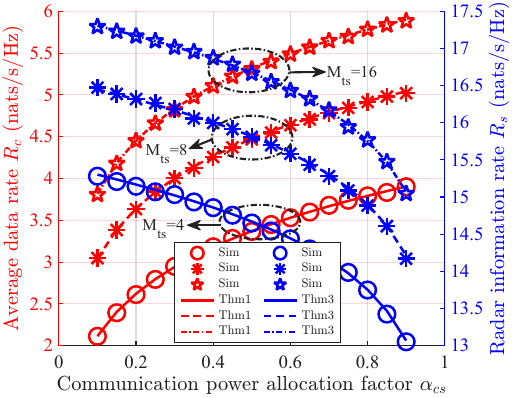}
			\label{fig:hotspot_region_communication_sensing_tradeoff_ex}
		\end{subfigure}
		\hfill
		\begin{subfigure}[t]{0.48\textwidth}
			\centering
			\includegraphics[width = 0.8\linewidth]{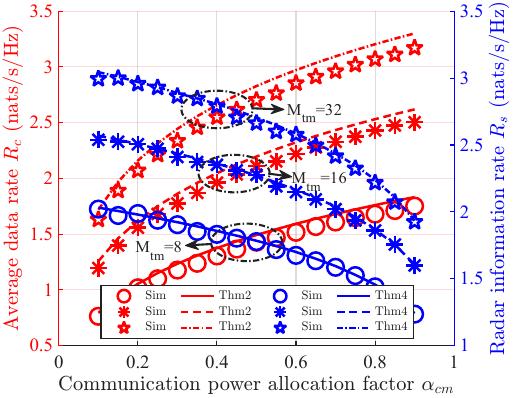}
			\label{fig:non_hotspot_region_communication_sensing_tradeoff_ex}
		\end{subfigure}
		\caption{\protect\hspace{0.5em}Communication-sensing tradeoff versus the communication power allocation factor $\alpha_c$. (a) Hotspot region. (b) Non-hotspot region.}
		\label{fig:communication_sensing_tradeoff_combined}
	\end{figure*}
	\begin{figure*}[t]
		\centering
		\begin{subfigure}[t]{0.48\textwidth}
			\centering
			\includegraphics[width = 0.8\linewidth]{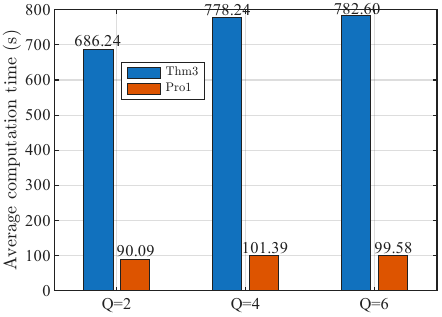}
			\label{fig:hotspot_region_target_mu_lambda_h_time_ex}
		\end{subfigure}
		\hfill
		\begin{subfigure}[t]{0.48\textwidth}
			\centering
			\includegraphics[width = 0.8\linewidth]{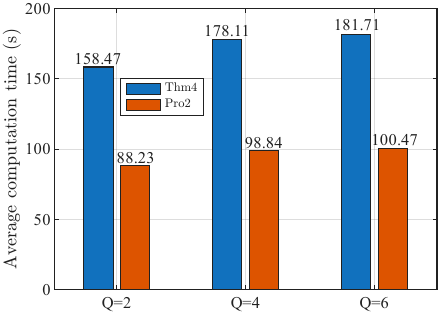}
			\label{fig:non_hotspot_region_target_lambda_m_time_ex}
		\end{subfigure}
		\caption{\protect\hspace{0.5em}Computational efficiency comparison of the analytical and proposed approximation methods. (a) Comparison of the computation time of Theorem \ref{thm:hotspot sensing} and Proposition \ref{prop:hotspot sensing}. (b) Comparison of the computation time of Theorem \ref{thm:non-hotspot sensing} and Proposition \ref{prop:non-hotspot sensing}.}
		\label{fig:Average_computation_time_combined}
	\end{figure*}
	
	\subsection{Non-Hotspot Region}
	\label{sec:non-hotspot region sensing}
	We next investigate the sensing performance for the typical target located in the non-hotspot region. Following the same conditional analysis approach as in the hotspot case, but without conditioning on $r_h$, we derive an approximate analytical expression for the radar information rate, as presented in the following theorem.
	\begin{theorem}
		\label{thm:non-hotspot sensing} 
		The radar information rate of a typical target located in the non-hotspot region can be approximated as
		\begin{equation}
			\label{equ-thm4:non-hotspot region rate}
			\begin{split}
				R_{s,2} & = \int_{0}^{\infty} \frac{1}{s} \int_{0}^{\infty} \int_{0}^{r_Q} f(r_1,r_Q) \left(1-\mathcal{L}_{S_{s,2}}\left(s \middle|r_1,r_Q \right) \right) \\
				& \times \mathcal{L}_{I_{s,2}^1}\left(s \middle|r_1,r_Q \right) \mathcal{L}_{I_{s,2}^2}\left(s \middle|r_1 \right) dr_1 dr_Q ds,
			\end{split}
		\end{equation}
	\end{theorem}
	where
	\begin{equation}
		\label{equ:thm4-1}
		\begin{split}
			& \mathcal{L}_{S_{s,2}}\left(s \middle|r_1,r_Q \right) = \big(1+E_m r_1^{-\beta} \big)^{-M_4} \big(1+E_m r_Q^{-\beta} \big)^{-M_4} \\
			& \times \bigg(\frac{2 E_m^\frac{2}{\beta}}{\beta(r_Q^2-r_1^2)} (\mathcal{H}_4(t_{Qm})-\mathcal{H}_4(t_{1m})) \bigg)^{Q-2},
		\end{split}
	\end{equation}
	\begin{equation}
		\label{equ:thm4-2}
		\begin{split}
			& \mathcal{L}_{I_{s,2}^1}\left(s \middle|r_1,r_Q \right) \\
			& = \exp\bigg(-\lambda_m \int_{0}^{2 \pi} \int_{r_Q}^{\infty} \mathcal{G}_{12}(s,r_1,r_Q,r,\theta) r dr d\theta \bigg),
		\end{split}
	\end{equation}
	\begin{equation}
		\label{equ:thm4-3}
		\begin{split}
			& \mathcal{L}_{I_{s,2}^2}\left(s \middle|r_1 \right) \\
			& = \exp\left(-\lambda_h \int_{0}^{2 \pi} \int_{R}^{\infty} \mathcal{G}_{13}(s,r_1,r,\theta) r dr d\theta \right),
		\end{split}
	\end{equation}
	where $\mathcal{H}_4(t)=\frac{t^{a_4}}{a_4} {}_2F_1(a_4,b;a_4+1;t)$, $a_4=M_4+\frac{2}{\beta}$. The auxiliary functions are expressed as $\mathcal{G}_{12}(s,r_1,r_Q,r,\theta)=1-\frac{1}{(1+A_{ms} d_m^{-\beta})(1+B_{ms} d_m^{-\beta})^{K_m}}$ and $\mathcal{G}_{13}(s,r_1,r,\theta )=1-\exp\big[-\mu\big(1-\frac{1}{(1+A_{ss} d_m^{-\beta})(1+B_{ss} d_m^{-\beta})^{K_s}} \big) \big]$. The relevant parameters are expressed as follows: $M_4=\frac{(M_{tm}-K_m)(M_{tm}+1)}{K_m}$, $E_m=\frac{s \sigma^2 M_{rm} P_m^s K_m}{M_{tm}+1}$, $t_{1m}=\frac{1}{1+E_m r_1^{-\beta}}$, $t_{Qm}=\frac{1}{1+E_m r_Q^{-\beta}}$ and $d_m=\sqrt{r^2+r_1^2-2 r r_1 \cos(\theta)}$. $f(r_1,r_Q)=\lambda_m^2 2 \pi r_1 2 \pi r_Q \frac{[\lambda_m(\pi r_Q^2-\pi r_1^2)]^{Q-2}}{(Q-2)!} \exp(-\lambda_m \pi r_Q^2) (Q \ge 2)$ is the joint PDF of the distances $r_1$ and $r_Q$.
	
	\textit{Proof:} Please refer to Appendix \ref{app:proof 8}.
	
	Given the multiple nested integrals in Theorem \ref{thm:non-hotspot sensing}, Proposition \ref{prop:non-hotspot sensing} provides a tractable expression to facilitate numerical evaluation.
	\begin{proposition}
		\label{prop:non-hotspot sensing}
		Under the proposed approximation, the radar information rate of a typical target located in the non-hotspot region can be approximated as
		\begin{equation}
			\label{equ-pro2:non-hotspot region rate}
			\begin{split}
				R_{s,2} & = \int_{0}^{\infty} \frac{1}{s} \int_{0}^{\infty} \int_{0}^{r_Q} f(r_1,r_Q) \left(1-\mathcal{L}_{S_{s,2}}\left(s \middle|r_1,r_Q \right) \right) \\
				& \times \mathcal{L}_{I_{s,2}^{1a}}\left(s \middle|r_1,r_Q \right) \mathcal{L}_{I_{s,2}^{2a}}\left(s \middle|r_1 \right) dr_1 dr_Q ds,
			\end{split}
		\end{equation}
	\end{proposition}
	where $\mathcal{L}_{S_{s,2}}\left(s \middle|r_1,r_Q \right)$ remains unchanged. Thus, we obtain
	\begin{equation}
		\label{equ:pro2-1}
		\begin{split}
			& \mathcal{L}_{I_{s,2}^{1a}}\left(s \middle|r_1,r_Q \right) = \\
			& \exp\bigg(-\lambda_m \bigg(\frac{2 \pi}{\beta} \mathcal{G}_{14}(s,r_1,r_Q)-\frac{\pi r_1^2 r_Q}{2} g_m^{\prime}(r_Q) \bigg) \bigg)
		\end{split},
	\end{equation}
	\begin{equation}
		\label{equ:pro2-2}
		\begin{split}
			& \mathcal{L}_{I_{s,2}^{2a}}\left(s \middle|r_1 \right) = \\
			& \exp\bigg(-\lambda_h \bigg( 2 \pi \int_{R}^{\infty} g(r) r dr - \frac{\pi r_1^2 R}{2} g^{\prime}(R) \bigg)  \bigg),
		\end{split}
	\end{equation}
	where we define the relevant auxiliary functions as follows: $\mathcal{G}_{14}(s,r_1,r_Q)=D_{0s} A_{ms}^{\frac{2}{\beta}-1} \big[B\big(\frac{2}{\beta},1-\frac{2}{\beta} \big)-B\big(u_{Q2},\frac{2}{\beta},1-\frac{2}{\beta} \big) \big]+\sum_{k=1}^{K_m} D_{ks} B_{ms}^{\frac{2}{\beta}-k} \big[B\big(\frac{2}{\beta},k-\frac{2}{\beta} \big)-B\big(v_{Q2},\frac{2}{\beta},k-\frac{2}{\beta} \big) \big]$, $g_m(r )=1-\frac{1}{(1+A_{ms} r^{-\beta})(1+B_{ms} r^{-\beta})^{K_m}}$ and $g_m^{\prime}(r)=-\beta r^{-\beta-1} \frac{S_m}{h_m}$. The relevant parameters are expressed as follows: $u_{Q2}=\frac{r_Q^{\beta}}{r_Q^{\beta}+A_{ms}}$, $v_{Q2}=\frac{r_Q^{\beta}}{r_Q^{\beta}+B_{ms}}$, $S_m=\frac{A_{ms}}{1+A_{ms} r^{-\beta}}+\frac{B_{ms} K_m}{1+B_{ms} r^{-\beta}}$ and $h_m=(1+A_{ms} r^{-\beta})(1+B_{ms} r^{-\beta})^{K_m}$.
	
	\textit{Proof:} Please refer to Appendix \ref{app:proof 9}.
	
	Based on Proposition \ref{prop:non-hotspot sensing}, we further consider a special case where the typical target is sensed only by its nearest MBS. The corresponding simplified expression is presented in the following corollary.
		\begin{corollary}
		\label{cor:non-hotspot single MBS sensing}
		When the typical target in the non-hotspot region is only sensed by its nearest MBS, i.e., $Q=1$, the approximate radar information rate in Proposition \ref{prop:non-hotspot sensing} can be further simplified as
		\begin{equation}
			\label{equ-cor4:non-hotspot region rate}
			\begin{split}
				R_{s,2} & = \int_{0}^{\infty} \frac{1}{s} \int_{0}^{\infty} f(r_1) \left(1-\mathcal{L}_{S_{s,2}}\left(s \middle|r_1 \right) \right) \mathcal{L}_{I_{s,2}^{1a}}\left(s \middle|r_1 \right) \\
				& \times \mathcal{L}_{I_{s,2}^{2a}}\left(s \middle|r_1 \right) dr_1 ds,
			\end{split}
		\end{equation}
	\end{corollary} 
	where $\mathcal{L}_{I_{s,2}^{2a}}\left(s \middle|r_1 \right)$ remains unchanged, and we obtain
	\begin{equation}
		\label{equ:cor4-1}
		\begin{split}
			\mathcal{L}_{S_{s,2}}\left(s \middle|r_1 \right) = \big(1+E_m r_1^{-\beta} \big)^{-M_4},
		\end{split}
	\end{equation}
	\begin{equation}
		\label{equ:cor4-2}
		\begin{split}
			&\mathcal{L}_{I_{s,2}^{1a}}\left(s \middle|r_1 \right) \\
			& = \exp\bigg(-\lambda_m\bigg(\frac{2 \pi}{\beta} \mathcal{G}_{15}(s,r_1)-\frac{\pi r_1^3}{2} g_m^{\prime}(r_1) \bigg) \bigg),
		\end{split}
	\end{equation}
	where the corresponding auxiliary function can be expressed as $\mathcal{G}_{15}(s,r_1)=D_{0s} A_{ms}^{\frac{2}{\beta}-1} \big[B\big(\frac{2}{\beta},1-\frac{2}{\beta} \big)-B\big(u_2,\frac{2}{\beta},1-\frac{2}{\beta} \big) \big]+\sum_{k=1}^{K_m} D_{ks} B_{ms}^{\frac{2}{\beta}-k} \big[B\big(\frac{2}{\beta},k-\frac{2}{\beta} \big)-B\big(v_2,\frac{2}{\beta},k-\frac{2}{\beta} \big) \big]$. The relevant parameters are expressed as follows: $u_2=\frac{r_1^{\beta}}{r_1^{\beta}+A_{ms}}$ and $v_2=\frac{r_1^{\beta}}{r_1^{\beta}+B_{ms}}$.
	
	\textit{Proof:} Please refer to Appendix \ref{app:proof 10}.
	
	\section{Simulation Results}
	\label{sec:simulation results}
	This section provides numerical validations of the derived approximate analytical expressions and investigates how key parameters affect the communication-sensing performance of the heterogeneous ISAC network. Monte Carlo simulations are conducted to validate the approximated analytical expressions derived in Sections \ref{sec:communication} and \ref{sec:sensing}. The system parameters are set as follows: The total transmit powers of the SBSs and MBSs are set to $P_s=1W$ and $P_m=40W$, respectively. The path loss exponent is set to $\beta=4$ and the average RCS of the target is set to $\sigma=1$.
	\subsection{Communication Performance in Hotspot Region}
	Fig. \hyperref[fig:hotspot_region_mu_lambda_combined]{\ref*{fig:hotspot_region_mu_lambda_combined} (a)} illustrates $R_c$ versus $\mu$ for different $L$. Theorem \ref{thm:hotspot communication} closely matches the simulations. As $\mu$ increases, $R_c$ decreases for all $L$, indicating that under a fixed overall SBS density, a more concentrated SBS deployment degrades communication performance because the increased intra-hotspot interference outweighs the benefits of reduced serving distances and inter-hotspot interference. Increasing $L$ significantly improves $R_c$ when $L$ is relatively small, owing to cooperating transmission gain and fewer non-serving SBSs in the hotspot. However, the marginal gain diminishes as $L$ grows because additional cooperating SBSs are farther away and contribute weaker desired signals due to path loss, while the strongest nearby interferers have already been excluded.

	The relationship between $R_c$ and $L$ under different $M_{ts}$ is depicted in Fig. \hyperref[fig:hotspot_non_hotspot_region_L_combined]{\ref*{fig:hotspot_non_hotspot_region_L_combined} (a)}. $R_c$ rises sharply for small $L$ and then grows approximately linearly as $L$ increases. Initially, recruiting nearby SBSs strengthens the desired signal and removes dominant intra-hotspot interferers. With a larger $L$, additional SBSs lie farther away and their contributions to signal enhancement and interference suppression weaken due to path loss, so $R_c$ grows at a relatively steady pace. More transmit antennas yield higher $R_c$ by providing additional spatial degrees of freedom and improving the desired signal gain, while the marginal gain decreases as $M_{ts}$ increases.
	\subsection{Communication Performance in Non-Hotspot Region}
	Fig. \hyperref[fig:non_hotspot_region_lambda_m_combined]{\ref*{fig:non_hotspot_region_lambda_m_combined} (a)} examines $R_c$ versus $\lambda_m$ for different $L$. Theorem \ref{thm:non-hotspot communication} agrees well with simulations. $R_c$ increases with $\lambda_m$, but the growth rate gradually declines. Enlarging $\lambda_m$ initially shortens serving distances and strengthens the desired signal power. However, as $\lambda_m$ further increases, both the serving and interfering MBS distances shrink and the number of interfering MBSs grows, so the desired signal enhancement is offset by the increased MBS interference, causing the rate improvement to diminish. Interestingly, larger $L$ yields more pronounced improvements with increasing $\lambda_m$, highlighting the synergy between MBS densification and cooperative transmission.

	$R_c$ versus $L$ under different $M_{tm}$ is characterized in Fig. \hyperref[fig:hotspot_non_hotspot_region_L_combined]{\ref*{fig:hotspot_non_hotspot_region_L_combined} (b)}. Increasing $L$ continuously enhances $R_c$, but with diminishing marginal returns. Because MBSs are deployed over the entire plane, so additional cooperating MBSs are generally farther from the typical user. Their desired signal contributions weaken due to path loss, and excluding these relatively distant MBSs yields less interference reduction. This contrasts with hotspot regions, where cooperating SBSs are confined to a finite hotspot region and their distances to the typical user are bounded by the hotspot geometry, so newly added SBSs continue to provide non-negligible signal enhancement and interference mitigation, sustaining the near-linear rate growth.
	\subsection{Sensing Performance in Hotspot Region}
	Fig. \hyperref[fig:hotspot_region_mu_lambda_combined]{\ref*{fig:hotspot_region_mu_lambda_combined} (b)} shows $R_s$ versus $\mu$ for different $Q$. Theorem \ref{thm:hotspot sensing} agrees well with simulations, and the marginal discrepancy between Proposition \ref{prop:hotspot sensing} and Theorem \ref{thm:hotspot sensing} confirms the effectiveness of the approximation. Unlike $R_c$ in Fig. \hyperref[fig:hotspot_region_mu_lambda_combined]{\ref*{fig:hotspot_region_mu_lambda_combined} (a)}, increasing $\mu$ under a fixed overall SBS density yields a higher $R_s$, since sensing benefits from reduced echo distances and inter-hotspot interference, which outweighs the increased intra-hotspot interference. Notably, the discrepancy between Theorem \ref{thm:hotspot sensing} and Proposition \ref{prop:hotspot sensing} shrinks as $Q$ increases. A larger $Q$ pushes the interference boundary $r_Q$ outward, making the distances from intra-hotspot interfering SBSs to the nearest sensing SBS approach their distances to the target, while sparse deployment of hotspots makes the ratio $\frac{r_1}{r}$ sufficiently small to satisfy the precondition of the second-order Taylor expansion in Proposition \ref{prop:hotspot sensing}.

	$R_s$ as a function of $Q$ for different $M_{ts}$ is shown in Fig. \hyperref[fig:hotspot_non_hotspot_region_Q_combined]{\ref*{fig:hotspot_non_hotspot_region_Q_combined} (a)}. $R_s$ rises rapidly for small $Q$ and then grows near-linearly. Initially, the cooperating SBSs are close to the target, thereby significantly enhancing the desired echo signal and eliminating dominant nearby interferers. Subsequently recruited SBSs are farther away, and their contributions to signal enhancement and interference suppression become weaker due to path loss.
	\subsection{Sensing Performance in Non-Hotspot Region}
	Fig. \hyperref[fig:non_hotspot_region_lambda_m_combined]{\ref*{fig:non_hotspot_region_lambda_m_combined} (b)} portrays $R_s$ versus $\lambda_m$ for different $Q$. Unlike $R_c$ in Fig. \hyperref[fig:non_hotspot_region_lambda_m_combined]{\ref*{fig:non_hotspot_region_lambda_m_combined} (a)}, where the rate improvement gradually diminishes, increasing $\lambda_m$ significantly enhances $R_s$. Because sensing relies on double path loss links and echo power is highly sensitive to propagation distances. A larger $\lambda_m$ substantially reduces propagation distances, mitigating severe echo attenuation. Expanding $Q$ consistently elevates $R_s$ by aggregating echo energy from multiple dispersed viewpoints and excluding more dominant nearby MBSs. Notably, larger $Q$ yields a steeper growth trajectory as $\lambda_m$ increases, revealing a synergy between dense MBS deployment and cooperative sensing. Moreover, Theorem \ref{thm:non-hotspot sensing} is well-validated by the simulations, its analytical curves almost perfectly overlap with Proposition \ref{prop:non-hotspot sensing}, since the relatively large inter-site distance between adjacent MBSs renders $\frac{r_1}{r}$ sufficiently small to satisfy the prerequisite of the second-order Taylor expansion.

	The dependence of $R_s$ on $Q$ under different $M_{tm}$ is characterized in Fig. \hyperref[fig:hotspot_non_hotspot_region_Q_combined]{\ref*{fig:hotspot_non_hotspot_region_Q_combined} (b)}. Unlike $R_s$ in Fig. \hyperref[fig:hotspot_non_hotspot_region_Q_combined]{\ref*{fig:hotspot_non_hotspot_region_Q_combined} (a)}, the non-hotspot curve exhibits a saturating trend. This distinction stems from the underlying spatial point processes. MBSs follow a HPPP without spatial boundaries, so the distance to the newly incorporated $Q$-th nearest MBS grows rapidly with $Q$, and severe path loss renders its contributions to both desired echo energy and interference suppression negligible, driving $R_s$ toward saturation. Conversely, SBSs follow a MCP with a finite hotspot radius $R$, so the distance to any additionally recruited SBS is geometrically bounded, allowing them to provide non-negligible signal gains and effective intra-hotspot interference suppression, thereby preserving relatively steady linear growth.
	\subsection{Communication-Sensing Tradeoff}
	Fig. \hyperref[fig:communication_sensing_tradeoff_combined]{\ref*{fig:communication_sensing_tradeoff_combined} (a)} delineates the communication-sensing tradeoff in hotspot regions: $R_c$ monotonically ascends while $R_s$ decreases with $\alpha_{cs}$. At low $\alpha_{cs}$ ($0.1 \sim 0.3$), $R_c$ improves significantly due to the effective use of communication power under dense SBS deployment, with this gain becoming more pronounced as $M_{ts}$ increases. At high $\alpha_{cs}$ ($0.7 \sim 0.9$), $R_s$ drops precipitously due to reduced sensing power and severe double path loss. This decline becomes steeper as $M_{ts}$ increases, indicating a stronger impact of communication power allocation on $R_s$.

	The corresponding tradeoff in the non-hotspot region is shown in Fig. \hyperref[fig:communication_sensing_tradeoff_combined]{\ref*{fig:communication_sensing_tradeoff_combined} (b)}. Although the trends mirror those in Fig. \hyperref[fig:communication_sensing_tradeoff_combined]{\ref*{fig:communication_sensing_tradeoff_combined} (a)}, the sensitivities differ markedly. At low $\alpha_{cm}$ ($0.1 \sim 0.3$), $R_c$ increases more gradually because the distant MBSs result in severe signal attenuation, reducing the effectiveness of additional communication power. In contrast, the proximity between hotspot users and SBSs enables more efficient communication power utilization. At high $\alpha_{cm}$ ($0.7 \sim 0.9$), $R_s$ declines relatively gently because the MBS possesses a higher total transmit power, thereby maintaining substantial absolute sensing power even at low allocation ratios and avoiding a precipitous collapse in echo energy.

	As discussed above, the optimal power allocation strategy is scenario-dependent, requiring dynamic functional prioritization. Specifically, the hotspot region favors a sensing-centric strategy. At low $\alpha_{cs}$ ($0.1 \sim 0.3$), $R_s$ remains a high level, while even a slight increase in $\alpha_{cs}$ significantly improves $R_c$. For a better balance, a moderate $\alpha_{cs}$ ($0.4 \sim 0.6$) further enhances $R_c$ with only a mild degradation in $R_s$. In contrast, the non-hotspot region favors a communication-centric strategy. A higher $\alpha_{cm}$ ($0.6 \sim 0.8$) allows $R_c$ to reach a dominant level, while $R_s$ declines gradually. For a more balanced tradeoff, a moderate $\alpha_{cm}$ ($0.4 \sim 0.6$) improves $R_s$ while maintaining satisfactory $R_c$. Overall, the hotspot region favors a sensing-anchored, communication-compensated strategy with low-to-moderate allocation factors, whereas the non-hotspot region favors a communication-dominated, sensing-conceded strategy with moderate-to-high allocation factors.
	\subsection{Computational Efficiency of the Proposed Approximation}
	Fig. \hyperref[fig:Average_computation_time_combined]{\ref*{fig:Average_computation_time_combined} (a)} compares the average computation time of Theorem \ref{thm:hotspot sensing} and Proposition \ref{prop:hotspot sensing}. The computation time is averaged over different $\mu$ while keeping the overall SBS density fixed. Proposition \ref{prop:hotspot sensing} substantially reduces the computation time compared with Theorem \ref{thm:hotspot sensing}. Specifically, Proposition \ref{prop:hotspot sensing} achieves speedups of approximately $7.62\times$, $7.68\times$, and $7.86\times$ for $Q=2$, $Q=4$, and $Q=6$, respectively. These results demonstrate that the proposed approximation can significantly improve computational efficiency.

	The average computation time of Theorem \ref{thm:non-hotspot sensing} and Proposition \ref{prop:non-hotspot sensing} are compared for different $Q$, as shown in Fig. \hyperref[fig:Average_computation_time_combined]{\ref*{fig:Average_computation_time_combined} (b)}. For each given $Q$, the computation time is averaged over different $\lambda_m$. Proposition \ref{prop:non-hotspot sensing} consistently requires less computation time than Theorem \ref{thm:non-hotspot sensing}. In particular, Proposition \ref{prop:non-hotspot sensing} reduces the computation time by approximately $44.3\%$, $44.5\%$, and $44.7\%$ for $Q=2$, $Q=4$, and $Q=6$, respectively. These results demonstrate that Proposition \ref{prop:non-hotspot sensing} offers a clear computational advantage over Theorem \ref{thm:non-hotspot sensing}.
	\section{Conclusion}
	\label{sec:conclusion}
	This paper investigated cooperative ISAC in HetNets. Using stochastic geometry, we derived analytical expressions for the average data rate and radar information rate in both hotspot and non-hotspot regions. Numerical results revealed that under a fixed overall SBS density, a dispersed SBS deployment favors communication, whereas a concentrated deployment benefits sensing. Thus, the hotspot configuration should be carefully tuned to balance the communication-sensing tradeoff. Increasing the cooperation scale and deploying additional transmit antennas both yield diminishing marginal gains.  Notably, the diminishing returns from expanding the cooperation scale exhibit distinct spatial patterns: the bounded hotspot radius sustains near-linear performance growth, whereas the unbounded non-hotspot region drives performance toward saturation. Furthermore, a synergy between the cooperation scale and the MBS deployment density emerges in the non-hotspot region, demonstrating that the non-hotspot region is inherently more suitable for larger-scale cooperation. Finally, power allocation is scenario-dependent: a low communication power allocation factor is preferable in hotspot regions, whereas a high factor is beneficial in the non-hotspot region.
	\appendices
	\section{Proof of Theorem \ref{thm:hotspot communication}}
	\label{app:proof 1}
	According to \cite{6596082}, the small-scale fading parameter of the desired signal power follows a Gamma distribution $g_l \sim \Gamma(M_{ts}-K_s,1)$. The small-scale fading parameters associated with the sensing interference from both SBSs and MBSs follow $g_s^s,g_m^s \sim \Gamma(1,1)$. Following the effective interference channel approximation adopted in \cite{10735119}, we neglect the correlation among the interference gains associated with different transmit beams at each interfering BS. Under independent Rayleigh fading and unit-norm beamforming, the interference gain of each individual beam follows a Gamma distribution $\Gamma(1,1)$. Consequently, the aggregate communication interference gains from SBSs and MBSs are approximated by Gamma distributions $g_s^c \sim \Gamma(K_s,1)$ and $g_m^c \sim \Gamma(K_m,1)$, respectively. Based on \eqref{equ-thm1:hotspot region rate}, we first derive the conditional LT of the desired signal power
	\begin{equation}
		\label{equ:Appendix A:1}
		\begin{split}
			& \mathcal{L}_{S_{c,1}}\left(s \middle|r_h,r_L \right) = \mathbb{E}\big[e^{-s\sum_{l=1}^L \frac{P_s^c}{K_s} g_l \| \mathbf{d}_l \|^{-\beta}} \big] \\
			& \overset{(a)}{=} \mathbb{E}_{\Phi_c} \bigg[\prod_{l=1}^L \mathbb{E}_{g_l}\big[e^{-B_{sc} g_l \| \mathbf{d}_l \|^{-\beta}} \big] \bigg] \\
			& \overset{(b)}{=} \mathbb{E}_{\Phi_c} \bigg[\prod_{l=1}^L \big(1+B_{sc} \| \mathbf{d}_l \|^{-\beta} \big)^{-M_1} \bigg] \\
			& \overset{(c)}{=} \big(1+B_{sc} r_L^{-\beta} \big)^{-M_1} \\
			& \times \bigg(\frac{1}{A(r_h,r_L)} \int_{\mathcal{D}_L} \frac{1}{(1+B_{sc} \| \mathbf{x} \|^{-\beta})^{M_1}} d\mathbf{x} \bigg)^{L-1}, 
		\end{split} 
	\end{equation}
	where $\mathcal{D}_L=\mathcal{B}(\mathbf{0},r_L) \cap \mathcal{B}(\mathbf{d}_h,R)$. $(a)$ follows from the independence between the small-scale fading parameters and the spatial distribution of the BSs. $(b)$ is obtained by applying the moment generating function (MGF) of the Gamma distribution. $(c)$ results from the conditional uniform distribution of the $L-1$ nearest SBSs within the intersection region, given $r_h$ and $r_L$, while the distance of the $L$-th nearest SBS is fixed at $r_L$ \cite{Haenggi_2012}. Next, we evaluate the integral in \eqref{equ:Appendix A:1} for the case $0 < r_L \leq R - r_h$
	\begin{equation}
		\label{equ:Appendix A:2}
		\begin{split}
			& \int_{\mathcal{D}_L} \frac{1}{(1+B_{sc} \| \mathbf{x} \|^{-\beta})^{M_1}} d\mathbf{x} \\
			& \overset{(a)}{=} \int_{0}^{2 \pi} \int_{0}^{r_L} \frac{1}{(1+B_{sc} r^{-\beta})^{M_1}} r dr d\theta \overset{(b)}{=}  \frac{2 \pi B_{sc}^{\frac{2}{\beta}}}{\beta} \times \\
			& \frac{t_{Ls}^{M_1+\frac{2}{\beta}}}{M_1+\frac{2}{\beta}} {}_2F_1\left(M_1+\frac{2}{\beta},1+\frac{2}{\beta};M_1+\frac{2}{\beta}+1;t_{Ls} \right),
		\end{split}
	\end{equation}
	where $(a)$ is derived by substituting the integration limits corresponding to the case $0 < r_L \leq R - r_h$. $(b)$ follows from the substitution $t=\frac{1}{1+B_{sc} r^{-\beta}}$ and the definition of the Gauss hypergeometric function. Substituting \eqref{equ:Appendix A:2} into \eqref{equ:Appendix A:1} yields \eqref{equ:thm1-2}. Similarly, \eqref{equ:thm1-3} can be obtained by following the same procedure. Next, we derive the conditional LT of the interference power from non-serving SBSs within the current hotspot region
	\begin{equation}
		\label{equ:Appendix A:3}
		\begin{split}
			& \mathcal{L}_{I_{c,1}^1}\left(s \middle|r_h,r_L \right) = \mathbb{E}\big[e^{-s \sum_{s \in \Phi_o \setminus \Phi_c} g_s \| \mathbf{d}_s \|^{-\beta}} \big] \\
			& = \mathbb{E}_{\Phi_o \setminus \Phi_c} \bigg[ \prod_{s \in \Phi_o \setminus \Phi_c} \mathbb{E}_{g_s}\big[e^{-A_{sc} g_s^s \| \mathbf{d}_s \|^{-\beta}} \times e^{-B_{sc} g_s^c \| \mathbf{d}_s \|^{-\beta}} \big] \bigg] \\
			& \overset{(a)}{\approx} \mathbb{E}_{\Phi_o \setminus \Phi_c} \bigg[ \prod_{s \in \Phi_o \setminus \Phi_c} \mathbb{E}_{g_s^s}\big[e^{-A_{sc} g_s^s \| \mathbf{d}_s \|^{-\beta}} \big] \\
			& \times \mathbb{E}_{g_s^c}\big[e^{-B_{sc} g_s^c \| \mathbf{d}_s \|^{-\beta}} \big] \bigg] \overset{(b)}{=} \mathbb{E}_{\Phi_o \setminus \Phi_c} \bigg[ \prod_{s \in \Phi_o \setminus \Phi_c} \\ 
			& \frac{1}{1+A_{sc} \| \mathbf{d}_s \|^{-\beta}} \frac{1}{(1+B_{sc} \| \mathbf{d}_s \|^{-\beta})^{K_s}} \bigg] \overset{(c)}{=} \exp\bigg(-\lambda_s \\
			&\int_{\mathcal{D}_I} \bigg(1 - \frac{1}{(1+A_{sc} \| \mathbf{y} \|^{-\beta})(1+B_{sc} \| \mathbf{y} \|^{-\beta})^{K_s}} \bigg) d\mathbf{y} \bigg),
		\end{split}
	\end{equation}
	where $\mathcal{D}_I=\mathcal{B}(\mathbf{d}_h,R) \setminus \mathcal{D}_L$. $(a)$ follows from the approximate independence between the small-scale fading parameters associated with sensing and communication interference from SBSs. $(b)$ is derived using the MGF of the Gamma distribution. $(c)$ is obtained by applying the PGFL of the PPP. For $0 < r_L \leq R - r_h$, the integral in \eqref{equ:Appendix A:3} can be expressed as follows
	\begin{equation}
		\label{equ:Appendix A:4}
		\begin{split}
			& \int_{\mathcal{D}_I} \bigg(1 - \frac{1}{(1+A_{sc} \| \mathbf{y} \|^{-\beta})(1+B_{sc} \| \mathbf{y} \|^{-\beta} )^{K_s}} \bigg) d\mathbf{y} \overset{(a)}{=} \\
			& \int_{0}^{2 \pi} \int_{r_L}^{r_{\max}(r_h,\theta)} \bigg(1 - \frac{1}{(1+A_{sc} r^{-\beta})(1+B_{sc} r^{-\beta})^{K_s}} \bigg) r dr \\
			& d\theta \overset{(b)}{=} \frac{1}{\beta} \int_{0}^{2\pi} \int_{t_L}^{t_{\max}} \frac{(t+A_{sc})(t+B_{sc})^{K_s}-t^{K_s+1}}{(t+A_{sc})(t+B_{sc} )^{K_s}} t^{\frac{2}{\beta}-1} dt \\
			& \overset{(c)}{=} \frac{1}{\beta} \int_{0}^{2\pi} \bigg[C_{0c}\int_{t_L}^{t_{\max}} \frac{t^{\frac{2}{\beta}-1}}{t+A_{sc}} dt +\sum_{k=1}^{K_s} C_{kc}\int_{t_L}^{t_{\max}} \\
			& \frac{t^{\frac{2}{\beta}-1}}{(t+B_{sc})^k} dt \bigg] d\theta \overset{(d)}{=} \frac{1}{\beta} \int_{0}^{2\pi} \bigg[C_{0c} A_{sc}^{\frac{2}{\beta}-1} \times \\
			& \Big[B\Big(u_{m1},\frac{2}{\beta},1-\frac{2}{\beta} \Big) - B\Big(u_{L1},\frac{2}{\beta},1-\frac{2}{\beta} \Big) \Big] + \sum_{k=1}^{K_s} C_{kc} \\
			& \times B_{sc}^{\frac{2}{\beta}-k} \Big[B\Big(v_{m1},\frac{2}{\beta},k-\frac{2}{\beta} \Big)-B\Big(v_{L1},\frac{2}{\beta},k-\frac{2}{\beta} \Big) \Big] \bigg] d\theta,
		\end{split}
	\end{equation}
	\begin{figure*}[t]
		\centering
		\begin{subfigure}[t]{0.48\textwidth}
			\centering
			\includegraphics[width = 0.8\linewidth]{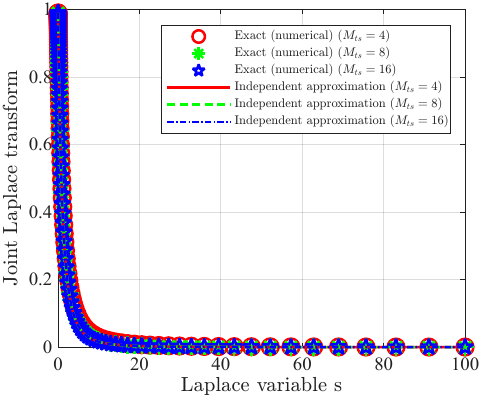}
			\label{fig:LT_comparison_linear}
		\end{subfigure}
		\hfill
		\begin{subfigure}[t]{0.48\textwidth}
			\centering
			\includegraphics[width = 0.8\linewidth]{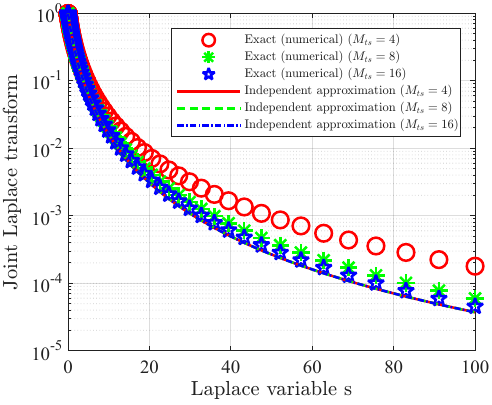}
			\label{fig:LT_comparison_log}
		\end{subfigure}
		\caption{\protect\hspace{0.5em}Comparison of the exact joint LT and the independent approximation. (a) Linear scale. (b) Logarithmic scale.}
		\label{fig:linear_log_combined}
	\end{figure*}
	
	\noindent where $(a)$ is obtained by substituting the integration domain corresponding to $0 < r_L \leq R - r_h$. $(b)$ is obtained by making the substitution $t=r^{\beta}$. $(c)$ is derived using partial fraction decomposition. $(d)$ employs the changes of variables $u=\frac{t}{t+A_{sc}}$ and $v=\frac{t}{t+B_{sc}}$, along with the definition of the incomplete Beta function. Substituting \eqref{equ:Appendix A:4} into \eqref{equ:Appendix A:3} yields \eqref{equ:thm1-7}. Similarly, \eqref{equ:thm1-8} can be derived by following the same procedure. It is worth noting that when $A_{sc}=B_{sc}$, the partial fraction decomposition used above is no longer applicable. In this case, the integral can be simplified by applying the binomial theorem, the substitution $t=\frac{1}{1+B_{sc} r^{-\beta}}$ and the definition of the incomplete Beta function. Since $A_{sc}=B_{sc}$ represents a special case, the detailed derivation is omitted for brevity. Similar cases encountered in subsequent derivations can be handled in this manner.
	
	\textbf{Validation of the Independence Approximation:} In deriving the conditional LT of the interference power in \eqref{equ:Appendix A:3}, we assumed that the sensing interference gain $g_s^s$ and the communication interference gain $g_s^c$ are independent for analytical tractability. Strictly speaking, due to the non-orthogonality of the ZF beams caused by the finite number of antennas, these two gains are correlated because they share the same channel vector. They become strictly independent only when the sensing beam is perfectly orthogonal to all communication beams. To validate the accuracy of this approximation, we evaluate the exact joint LT without the independence assumption. By substituting the definitions of $g_s^s$ and $g_s^c$ into the exponent, we can factor out the common channel vectors $\mathbf{h}_{s,1}^H$ and $\mathbf{h}_{s,1}$, yielding a complex Gaussian quadratic form
	\begin{equation}
		\begin{split}
			& e^{-A_{sc} g_s^s \| \mathbf{d}_s \|^{-\beta} - B_{sc} g_s^c \| \mathbf{d}_s \|^{-\beta}}=e^{-A g_s^s - B g_s^c} \\
			& = \exp\bigg(-A |\mathbf{h}_{s,1}^H \mathbf{w}_s^s|^2 -B \sum_{k=1}^{K_s} |\mathbf{h}_{s,1}^H \mathbf{w}_s^{c,k}|^2 \bigg) \\
			& = \exp\bigg(-A \mathbf{h}_{s,1}^H \mathbf{w}_s^s (\mathbf{w}_s^s)^H \mathbf{h}_{s,1} \\
			& - B \mathbf{h}_{s,1}^H \bigg(\sum_{k=1}^{K_s} \mathbf{w}_s^{c,k} (\mathbf{w}_s^{c,k})^H \bigg) \mathbf{h}_{s,1} \bigg) \\
			& = \exp\bigg(-\mathbf{h}_{s,1}^H \bigg[A \mathbf{w}_s^s (\mathbf{w}_s^s)^H + B \sum_{k=1}^{K_s} \mathbf{w}_s^{c,k} (\mathbf{w}_s^{c,k})^H \bigg] \mathbf{h}_{s,1} \bigg) \\
			& = \exp\big(-\mathbf{h}_{s,1}^H \mathbf{Q} \mathbf{h}_{s,1} \big).
		\end{split}
	\end{equation}
	Note that $\mathbf{Q} \in \mathbb{C}^{M_{ts} \times M_{ts}}$ is a Hermitian matrix. This is because for any column vector $\mathbf{w}$, $\mathbf{w}\mathbf{w}^H$ satisfies $(\mathbf{w}\mathbf{w}^H)^H=\mathbf{w}\mathbf{w}^H$, making it inherently Hermitian. Since the coefficients $A$ and $B$ are real positive numbers, the sum of these scaled Hermitian matrices guarantees that $\mathbf{Q}$ is a Hermitian matrix. Thus, $Q$ admits an eigenvalue decomposition $\mathbf{Q}=\mathbf{U}\mathbf{\Lambda}\mathbf{U}^H$, where $\mathbf{U} \in \mathbb{C}^{M_{ts} \times M_{ts}}$ is a unitary matrix and $\mathbf{\Lambda}=\text{diag}(\lambda_1, \cdots, \lambda_{M_{ts}})$ contains the real eigenvalues. Let $\mathbf{y}=\mathbf{U}^H \mathbf{h}_{s,1}=[y_1, \cdots, y_{M_{ts}}]^T$. Given that $\mathbf{h}_{s,1} \sim \mathcal{CN}(0,\mathbf{I}_{M_{ts}})$ and $\mathbf{U}$ is unitary, $\mathbf{y}$ remains a standard complex Gaussian vector, i.e., $\mathbf{y} \sim \mathcal{CN}(0,\mathbf{I}_{M_{ts}})$. The exact expected value can be calculated as
	\begin{equation}
		\begin{split}
			& \mathbb{E}\big[e^{-\mathbf{h}_{s,1}^H \mathbf{Q} \mathbf{h}_{s,1}} \big] = \mathbb{E}\big[e^{-\mathbf{h}_{s,1}^H \mathbf{U} \mathbf{\Lambda} \mathbf{U}^H \mathbf{h}_{s,1}} \big] \\
			& = \mathbb{E}\big[e^{-(\mathbf{U}^H \mathbf{h}_{s,1})^H \mathbf{\Lambda} \mathbf{U}^H \mathbf{h}_{s,1} } \big] = \mathbb{E}\big[e^{-\mathbf{y}^H \mathbf{\Lambda} \mathbf{y} } \big] \\
			& = \mathbb{E}\big[\prod_{i=1}^{M_{ts}} e^{-\lambda_i |y_i|^2} \big] = \prod_{i=1}^{M_{ts}} \mathbb{E}\big[e^{-\lambda_i |y_i|^2} \big].
		\end{split}
	\end{equation}
	Because the components $y_i$ are mutually independent, the expectation can be split. For a standard complex Gaussian variable $y_i \sim \mathcal{CN}(0,1)$, its squared magnitude $|y_i|^2$ follows an exponential distribution with unit mean. Using the MGF of the exponential distribution $\mathbb{E}[e^{-sX}]=\frac{1}{1+s}$, we obtain
	\begin{equation}
		\begin{split}
			& \mathbb{E}\big[e^{-A g_s^s - B g_s^c} \big] = \prod_{i=1}^{M_{ts}} \mathbb{E}\big[e^{-\lambda_i |y_i|^2} \big] = \prod_{i=1}^{M_{ts}} \frac{1}{1+\lambda_i} \\
			& = \frac{1}{\det(\mathbf{I}_{M_{ts}}+\mathbf{\Lambda})} = \frac{1}{\det(\mathbf{I}_{M_{ts}}+\mathbf{Q})},
		\end{split}
	\end{equation}
	where $\det(\cdot)$ denotes the determinant of a matrix. This exact analytical expression allows us to numerically calculate the joint LT without any independence assumptions. Meanwhile, the independence approximation yields the product form
	\begin{equation}
		\mathbb{E}\big[e^{-A g_s^s - B g_s^c} \big] \approx \frac{1}{(1+A)(1+B)^{K_s}}.
	\end{equation}
	We compare the exact and approximate LTs via Monte Carlo simulations for $M_{ts} \in \{4,8,16\}$. As shown in Fig. \hyperref[fig:linear_log_combined]{\ref*{fig:linear_log_combined} (a)}, all LTs exhibit a rapid decay to zero as $s$ increases. Over the entire range of the Laplace variable $s$ that significantly contributes to the final integration, the exact and approximate curves practically overlap, regardless of the number of antennas. To closely examine the potential discrepancy, we also plot the LTs in a logarithmic scale, as shown in Fig. \hyperref[fig:linear_log_combined]{\ref*{fig:linear_log_combined} (b)}. Under this magnified view, we observe that for $M_{ts} \ge 8$, the curves remain indistinguishable. Even in the case of a relatively small number of antennas $(M_{ts}=4)$, a slight separation only appears in the deep tail region (large $s$), which is caused by the non-orthogonality of the beams. Nevertheless, the absolute value of this discrepancy is extremely small (on the order of $10^{-3}$). Since the final performance metrics are computed by integrating over the Laplace variables $s$ (as shown in \eqref{equ-thm1:hotspot region rate}), the dominant contribution arises from the small $s$ region where the curves match closely. This mathematical observation explains why the analytical expressions based on the independent approximation agree well with the Monte Carlo simulation results presented in Figs. \ref{fig:hotspot_region_mu_lambda_combined} $\sim$ \ref{fig:communication_sensing_tradeoff_combined}.
	
	Next, we derive the LT of the interference power from non-serving SBSs in other hotspot regions
	\begin{equation}
		\label{equ:Appendix A:5}
		\begin{split}
			& \mathcal{L}_{I_{c,1}^2}(s) = \mathbb{E}\big[e^{-s \sum_{s \in \Phi \setminus \Phi_o} g_s \| \mathbf{d}_s \|^{-\beta}} \big] \\
			& \approx \mathbb{E}_{\Phi \setminus \Phi_o} \bigg[\prod_{s \in \Phi \setminus \Phi_o} \frac{1}{1+A_{sc} \| \mathbf{d}_s \|^{-\beta}} \frac{1}{(1+B_{sc} \| \mathbf{d}_s \|^{-\beta})^{K_s}} \bigg] \\
			& \overset{(a)}{=} \exp\bigg(-\lambda_h \int_{0}^{2\pi} \int_{R}^{\infty} \bigg(1-\exp\bigg[-\lambda_s \int_{0}^{2\pi} \int_{0}^{R} \\
			& \bigg(1 - \frac{1}{1+A_{sc} (r^2+\rho^2+2r\rho\cos(\theta-\phi))^{-\frac{\beta}{2}}} \times \\
			& \frac{1}{[1+B_{sc} (r^2+\rho^2+2r\rho\cos(\theta-\phi))^{-\frac{\beta}{2}}]^{K_s}} \bigg) \rho d\rho d\phi \bigg] \bigg) \\
			& r dr \theta \bigg) \overset{(b)}{=} \exp\bigg(-2 \pi \lambda_h \int_{R}^{\infty} \bigg(1-\exp\bigg[-\lambda_s \pi R^2 \\
			& \times \bigg(1-\frac{1}{(1+A_{sc} r^{-\beta})(1+B_{sc} r^{-\beta})^{K_s}} \bigg) \bigg] \bigg) r dr \bigg),
		\end{split}
	\end{equation}
	where $(a)$ is derived using the PGFL of the MCP \cite{5208529}. $(b)$ employs the cluster-center approximation. Under the sparse hotspot deployment assumption, the distance $r$ from the center of an interfering hotspot to the typical user at the origin is much larger than the hotspot radius $R$. Therefore, the distances from all SBSs within the same interfering hotspot to the typical user are approximated as equal to $r$, i.e., the distance from the hotspot center to the typical user \cite{8855839}. Having obtained \eqref{equ:thm1-9}, we proceed to derive the LT of the interference power from all MBSs
	\begin{equation}
		\label{equ:Appendix A:6}
		\begin{split}
			& \mathcal{L}_{I_{c,1}^3}(s) = \mathbb{E}\big[e^{-s\sum_{m \in \Phi_m} g_m \| \mathbf{d}_m \|^{-\beta} } \big] \\
			& \approx \mathbb{E}_{\Phi_m} \bigg[\prod_{m \in \Phi_m} \frac{1}{1+A_{mc} \| \mathbf{d}_m \|^{-\beta}} \frac{1}{(1+B_{mc} \| \mathbf{d}_m \|^{-\beta})^{K_m}} \bigg] \\
			& \overset{(a)}{=} \exp\bigg(-2 \pi \lambda_m \int_{0}^{\infty} \bigg(1-\frac{1}{1+A_{mc} r^{-\beta}} \times \\
			&\frac{1}{(1+B_{mc} r^{-\beta})^{K_m}} \bigg) r dr \bigg) \overset{(b)}{=} \exp\bigg(-\frac{2 \pi \lambda_m}{\beta} \int_{0}^{\infty} \\
			& \frac{(t+A_{mc})(t+B_{mc})^{K_m}-t^{K_m+1}}{(t+A_{mc})(t+B_{mc})^{K_m}} t^{\frac{2}{\beta}-1} dt \bigg) \overset{(c)}{=} \exp\bigg(- \\
			& \frac{2 \pi \lambda_m}{\beta} \bigg[D_{0c} \int_{0}^{\infty} \frac{t^{\frac{2}{\beta}-1}}{t+A_{mc}} dt + \sum_{k=1}^{K_m} D_{kc} \int_{0}^{\infty} \frac{t^{\frac{2}{\beta}-1}}{(t+B_{mc})^k} dt \bigg] \\
			& \bigg) \overset{(d)}{=} \exp\bigg(-\frac{2 \pi \lambda_m}{\beta} \Big[D_{0c} A_{mc}^{\frac{2}{\beta}-1} B\Big(\frac{2}{\beta},1-\frac{2}{\beta} \Big) + \sum_{k=1}^{K_m} D_{kc} \\
			& \times B_{mc}^{\frac{2}{\beta}-k} B\Big(\frac{2}{\beta},k-\frac{2}{\beta} \Big) \Big] \bigg),
		\end{split}
	\end{equation}
	where $(a)$ is obtained by applying the PGFL of the PPP. $(b)$ results from the change of variables $t=r^{\beta}$. $(c)$ is derived via partial fraction decomposition. $(d)$ employs the substitutions $u=\frac{t}{t+A_{mc}}$ and $v=\frac{t}{t+B_{mc}}$, together with the definitions of the Beta and incomplete Beta functions. Combining the above steps yields \eqref{equ:thm1-10}. Finally, substituting the derived results into \eqref{equ-thm1:hotspot region rate} and integrating with respect to the PDF of $r_h$ and the conditional PDF of $r_L$ given $r_h$ yields the average data rate of a typical user located in the hotspot region. This completes the proof.
	\section{Proof of Corollary \ref{cor:hotspot center communication}}
	\label{app:proof 2}
	When the typical user is located at the hotspot center, i.e., $r_h=0$, the geometric variables simplify to $r_{\max}(0,\theta)=R$, $\theta_0(0,r)=\pi$ and $A(0,r)=\pi r^2$. Consequently, the two geometric cases considered in Theorem \ref{thm:hotspot communication} reduce to a single case. Substituting these simplified geometric expressions into the conditional LTs in Theorem \ref{thm:hotspot communication} yields \eqref{equ:cor1-1} and \eqref{equ:cor1-2}, while the LTs of the interference from other hotspots and MBSs remain unchanged. Finally, substituting the resulting expressions and the distance distribution of the $L$-th nearest SBS into \eqref{equ-thm1:hotspot region rate} yields \eqref{equ-cor1:hotspot region rate}. This completes the proof.
	\section{Proof of Theorem \ref{thm:non-hotspot communication}}
	\label{app:proof 3}
	The small-scale fading parameter of the desired signal power follows a Gamma distribution $g_l \sim \Gamma(M_{tm}-K_m,1)$. Following the approach in Appendix \ref{app:proof 1}, the conditional LT of the desired signal power can be expressed as
	\begin{equation}
		\label{equ:Appendix C:1}
		\begin{split}
			& \mathcal{L}_{S_{c,2}}\left(s \middle|r_L \right) = \frac{1}{\big(1+B_{mc} r_L^{-\beta} \big)^{M_2}} \\
			& \times \bigg(\frac{1}{\pi r_L^2} \int_{0}^{2 \pi} \int_{0}^{r_L} \frac{1}{(1+B_{mc} r^{-\beta})^{M_2}} r dr d\theta \bigg)^{L-1}.
		\end{split}
	\end{equation}
	Evaluating the integral using the definition of the Gauss hypergeometric function yields \eqref{equ:thm2-1}. Next, since all non-serving MBSs are located outside $\mathcal{B}(\mathbf{0},r_L)$, applying the PGFL of the PPP gives
	\begin{equation}
		\label{equ:Appendix C:2}
		\begin{split}
			& \mathcal{L}_{I_{c,2}^1}\left(s \middle|r_L \right) = \exp\bigg(- 2 \pi \lambda_m \times \\
			& \int_{r_L}^{\infty} \bigg(1-\frac{1}{(1+A_{mc} r^{-\beta})(1+B_{mc} r^{-\beta})^{K_m}} \bigg) r dr \bigg).
		\end{split}
	\end{equation}
	By employing the same variable substitution and partial fraction decomposition as in Appendix \ref{app:proof 1}, \eqref{equ:Appendix C:2} reduces to \eqref{equ:thm2-2}. Furthermore, since all SBSs act as interfering nodes for the typical user in the non-hotspot region, their aggregate interference can be characterized using the same cluster-center approximation as in \eqref{equ:Appendix A:5}, leading to \eqref{equ:thm2-3}. Finally, substituting \eqref{equ:thm2-1} $\sim$ \eqref{equ:thm2-3} into \eqref{equ-thm2:non-hotspot region rate} yields the average data rate of a typical user located in the non-hotspot region. This completes the proof.
	\section{Proof of Corollary \ref{cor:non-hotspot single MBS communication}}
	\label{app:proof 4}
	Setting $L=1$ in Theorem \ref{thm:non-hotspot communication}, the typical user is served only by its nearest MBS. Therefore, the contribution from the remaining $L-1$ serving MBSs vanishes. The conditional LT of the desired signal power in \eqref{equ:thm2-1} reduces to \eqref{equ:cor2-1}. Moreover, replacing $r_L$ with $r_1$ in \eqref{equ:thm2-2} yields \eqref{equ:cor2-2}, while the LT of the interference from SBSs remains unchanged. Finally, substituting \eqref{equ:cor2-1} and \eqref{equ:cor2-2} into \eqref{equ-thm2:non-hotspot region rate} and averaging over the nearest MBS distance distribution yields \eqref{equ-cor2:non-hotspot region rate}. This completes the proof.
	\section{Proof of Theorem \ref{thm:hotspot sensing}}
	\label{app:proof 5}
	Under the adopted ZF beamforming scheme, the small-scale fading parameter of the desired echo signal power follows a Beta distribution $f_q \sim M_{ts} \operatorname{Beta}(M_{ts}-K_s,K_s)$. To facilitate the analytical derivation, we approximate $f_q$ by a Gamma distribution through the moment matching technique \cite{10769538}, \cite{7450690}. Specifically, the first two moments are expressed as $\mathbb{E}[f_q]=M_{ts}-K_s$ and $\mathrm{Var}(f_q )=\frac{K_s(M_{ts}-K_s)}{M_{ts}+1}$. Accordingly, the moment-matched Gamma distribution is expressed as $f_q \sim \Gamma\big(\frac{(M_{ts}-K_s)(M_{ts}+1 )}{K_s},\frac{K_s}{M_{ts}+1} \big)$. The small-scale fading parameters associated with the sensing interference from both SBSs and MBSs follow $f_s^s,f_m^s \sim \Gamma(1,1)$. Following the independent effective fading approximation adopted in Appendix \ref{app:proof 1}, the aggregate communication interference gains from SBSs and MBSs are approximated as $f_s^c \sim \Gamma(K_s,1)$ and $f_m^c \sim \Gamma(K_m,1)$, respectively. Based on \eqref{equ-thm3:hotspot region rate}, we first derive the conditional LT of the desired echo signal power. Conditioned on $r_h$, $r_1$ and $r_Q$, the distances to the nearest and $Q$-th nearest sensing SBSs are fixed, while the remaining $Q-2$ sensing SBSs are independently and uniformly distributed within the intersection of the hotspot and the annular region bounded by $r_1$ and $r_Q$. Using the Gamma distribution fading gains, we obtain
	\begin{equation}
		\label{equ:Appendix E:1}
		\begin{split}
			& \mathcal{L}_{S_{s,1}}\left(s \middle|r_h,r_1,r_Q \right) = \big(1+E_s r_1^{-\beta} \big)^{-M_3} \big(1+E_s r_Q^{-\beta} \big)^{-M_3} \\
			& \bigg(\frac{1}{A(r_h,r_Q)-A(r_h,r_1)} \int_{\mathcal{D}_{1Q}} \frac{1}{(1+E_s \| \mathbf{x} \|^{-\beta})^{M_3}} d\mathbf{x} \bigg)^{Q-2}
		\end{split}
	\end{equation}
	where $\mathcal{D}_{1Q}=(\mathcal{B}(\mathbf{0},r_Q) \setminus \mathcal{B}(\mathbf{0},r_1)) \cap \mathcal{B}(\mathbf{d}_h,R)$. By evaluating the integral considering the geometric relationships among $r_1$, $r_Q$, $R-r_h$ and $R+r_h$ and using Gauss hypergeometric function, the three expressions in \eqref{equ:thm3-2} $\sim$ \eqref{equ:thm3-4} are obtained. Then, we derive the conditional LT of the interference from non-sensing SBSs within the current hotspot. Since the $Q$ nearest SBSs participate in cooperative sensing, the interfering SBSs are distributed outside the disk of radius $r_Q$ centered at the typical target. Applying the PGFL of the PPP gives
	\begin{equation}
		\label{equ:Appendix E:2}
		\begin{split}
			& \mathcal{L}_{I_{s,1}^1}\left(s \middle|r_h,r_1,r_Q,\theta_1 \right) = \exp\bigg(-\lambda_s \int_{\mathcal{D}_I} \bigg(1 - \\
			& \frac{1}{(1+A_{ss} \| \mathbf{y}_1 \|^{-\beta})(1+B_{ss} \| \mathbf{y}_1 \|^{-\beta})^{K_s}} \bigg) d\mathbf{y}_1 \bigg),
		\end{split}
	\end{equation}
	where $\mathcal{D}_I=\mathcal{B}(\mathbf{d}_h,R) \setminus (\mathcal{B}(\mathbf{0},r_Q) \cap \mathcal{B}(\mathbf{d}_h,R))$ and $\mathbf{y}_1=\mathbf{y}-\mathbf{d}_1$. By expressing the integral in polar coordinates and considering whether $r_Q \leq R - r_h$, we obtain \eqref{equ:thm3-6} and \eqref{equ:thm3-7}. For the interference from SBSs in other hotspot regions, we apply the PGFL of the MCP and employ the cluster-center approximation to obtain \eqref{equ:thm3-8}. Similarly, applying the PGFL of the PPP and calculating the resulting integral using the same approach as in \eqref{equ:Appendix A:6} gives \eqref{equ:thm3-9}. Finally, using the conditional PDF of $\theta_1$ and the conditional joint PDF of $r_1$ and $r_Q$, we average the conditional radar information rate over $r_h$, $r_1$, $r_Q$ and $\theta_1$. Substituting the derived LTs into \eqref{equ-thm3:hotspot region rate} yields the radar information rate of a typical target located in a hotspot region. This completes the proof.
	\section{Proof of Proposition \ref{prop:hotspot sensing}}
	\label{app:proof 6}
	We first derive the approximate conditional LT of the interference from non-sensing SBSs within the current hotspot. To reduce the computational complexity, the distance $d_s$ between an interfering SBS and the nearest sensing SBS is approximated by the distance $r$ between the interfering SBS and the typical target, i.e., $d_s \approx r$. Accordingly, the interference function becomes
	\begin{equation}
		\label{equ:Appendix F:1}
		\begin{split}
			g_s(r) = 1-\frac{1}{(1+A_{ss} r^{-\beta})(1+B_{ss} r^{-\beta})^{K_s}}.
		\end{split}
	\end{equation}
	Substituting this approximation into \eqref{equ:thm3-6} and \eqref{equ:thm3-7}, followed by the change of variables $t=r^{\beta}$ and partial fraction decomposition, yields \eqref{equ:pro1-2} and \eqref{equ:pro1-3}, respectively. Then, we approximate the LT of the interference from SBSs in other hotspot regions. Under the cluster-center approximation, the distance from an interfering hotspot center to the nearest sensing SBS is given by
	\begin{equation}
		\label{equ:Appendix F:2}
		\begin{split}
			d_s = \sqrt{r^2+r_1^2-2 r r_1 \cos(\theta-\theta_1)}.
		\end{split}
	\end{equation}
	For sufficiently small $\frac{r_1}{r}$, applying a second-order Taylor expansion and integrating over the angular variable gives
	\begin{equation}
		\label{equ:Appendix F:3}
		\begin{split}
			& \int_{0}^{2 \pi} g(d_s) d\theta \overset{(a)}{=} \int_{0}^{2 \pi} \bigg(1-\exp\bigg[-\mu \bigg(1- \\
			& \frac{1}{(1+A_{ss} d^{-\beta})(1+B_{ss} d^{-\beta})^{K_s}} \bigg) \bigg] \bigg) d\theta = \int_{0}^{2\pi} g(d) d\theta \\
			& \overset{(b)}{\approx} \int_{0}^{2\pi} \Big[g(r) + g^{\prime}(r) (d-r) + \frac{1}{2} g^{\prime\prime}(r) (d-r)^2 \Big] d\theta \\
			& \overset{(c)}{\approx} 2 \pi g(r)+\frac{\pi r_1^2}{2} \Big[\frac{g^{\prime}(r)}{r}+g^{\prime\prime}(r) \Big],
		\end{split}
	\end{equation}
	where we can obtain $d=\sqrt{r^2+r_1^2-2rr_1\cos(\theta)}=r\sqrt{1+\left(\frac{r_1}{r} \right)^2-2 \frac{r_1}{r} \cos(\theta)}$. $(a)$ is obtained by exploiting the periodicity property of the integrand. $(b)$ follows from the second-order Taylor expansion. $(c)$ is obtained by applying the second-order Taylor expansion $(1+x)^{\frac{1}{2}} \approx 1+\frac{1}{2} x - \frac{1}{8} x^2$ and retaining terms up to second order in $\frac{r_1}{r}$. Therefore, the integral in \eqref{equ:thm3-8} can be approximated as
	\begin{equation}
		\label{equ:Appendix F:4}
		\begin{split}
			& \int_{R}^{\infty} \bigg(2\pi g(r)+\frac{\pi r_1^2}{2} \Big[\frac{g^{\prime}(r)}{r}+g^{\prime\prime}(r) \Big] \bigg) r dr \\
			& = 2\pi \int_{R}^{\infty} g(r) r dr + \frac{\pi r_1^2}{2} \int_{R}^{\infty} [g^{\prime}(r) + rg^{\prime\prime}(r)] dr \\
			& = 2\pi \int_{R}^{\infty} g(r) r dr + \frac{\pi r_1^2}{2} \int_{R}^{\infty} \frac{d[rg^{\prime}(r)]}{dr} dr \\
			& = 2\pi \int_{R}^{\infty} g(r) r dr + \frac{\pi r_1^2}{2} [rg^{\prime}(r)] \mid_{R}^{\infty} \\
			& = 2\pi \int_{R}^{\infty} g(r) r dr - \frac{\pi r_1^2 R}{2} g^{\prime}(R),
		\end{split}
	\end{equation}
	where the boundary term at infinity vanishes. Substituting the above result into \eqref{equ:thm3-8} yields \eqref{equ:pro1-4}. Finally, since the resulting approximate LTs are independent of $\theta_1$, averaging over its conditional PDF eliminates the angular integral in \eqref{equ-thm3:hotspot region rate}. Substituting the approximate LTs into \eqref{equ-thm3:hotspot region rate} yields \eqref{equ-pro1:hotspot region rate}. This completes the proof.
	\section{Proof of Corollary \ref{cor:hotspot center sensing}}
	\label{app:proof 7}
	Setting $r_h=0$, the typical target is located at the hotspot center, yielding $r_{\max}(0,\theta)=R$, $\theta_0(0,r)=\pi$ and $A(0,r)=\pi r^2$. Consequently, the $Q-2$ intermediate sensing SBSs are uniformly distributed within the annulus bounded by $r_1$ and $r_Q$. Substituting these geometric relationships into the conditional LT of the desired echo signal power in Theorem \ref{thm:hotspot sensing} and calculating the resulting radial integral yields \eqref{equ:cor3-1}. Next, we consider the interference from non-sensing SBSs within the current hotspot. Exploiting the rotational symmetry and applying a second-order Taylor expansion to the interference function gives
	\begin{equation}
		\label{equ:Appendix G:1}
		\begin{split}
			& \int_{0}^{2\pi} \int_{r_Q}^{R} g_s(d_s) r dr d\theta \\
			& \approx \int_{r_Q}^{R} \bigg(2\pi g_s(r)+\frac{\pi r_1^2}{2} \Big[\frac{g_s^{\prime}(r)}{r}+g_s^{\prime\prime}(r) \Big] \bigg) r dr \\
			& = 2\pi \int_{r_Q}^{R} g_s(r) r dr + \frac{\pi r_1^2}{2} [R g_s^{\prime}(R)-r_Q g_s^{\prime}(r_Q)].
		\end{split}
	\end{equation}
	Evaluating the radial integral using the same approach as in \eqref{equ:Appendix A:4} yields \eqref{equ:cor3-2}. Meanwhile, the approximate conditional LT of the interference from other hotspot regions and the conditional LT of the MBSs interference remain unchanged. Finally, substituting the above results and the joint distance distribution of $r_1$ and $r_Q$ into \eqref{equ-pro1:hotspot region rate} yields \eqref{equ-cor3:hotspot region rate}. This completes the proof. 
	\section{Proof of Theorem \ref{thm:non-hotspot sensing}}
	\label{app:proof 8}
	Similar to Appendix \ref{app:proof 5}, the small-scale fading parameter of the desired echo signal power can be approximated by a Gamma distribution as $f_q \sim \Gamma\big(\frac{(M_{tm}-K_m)(M_{tm}+1)}{K_m},\frac{K_m}{M_{tm}+1} \big)$. Based on \eqref{equ-thm4:non-hotspot region rate}, we first derive the conditional LT of the desired echo signal power. Conditioned on the distances $r_1$ and $r_Q$ from the typical target to the nearest and the $Q$-th nearest sensing MBSs, respectively, the remaining $Q-2$ sensing MBSs are independently and uniformly distributed within $\mathcal{B}(\mathbf{0},r_Q) \setminus \mathcal{B}(\mathbf{0},r_1)$. Exploiting the Gamma distribution fading gains, we obtain
	\begin{equation}
		\label{equ:Appendix H:1}
		\begin{split}
			& \mathcal{L}_{S_{s,2}}\left(s \middle|r_1,r_Q \right) = \big(1+E_m r_1^{-\beta} \big)^{-M_4} \big(1+E_m r_Q^{-\beta} \big)^{-M_4} \times \\
			& \bigg(\frac{1}{\pi r_Q^2-\pi r_1^2} \int_{0}^{2\pi} \int_{r_1}^{r_Q} \frac{1}{(1+E_m r^{-\beta})^{M_4}} r dr d\theta \bigg)^{Q-2}.
		\end{split}
	\end{equation}
	Applying the substitution $t=\frac{1}{1+E_m r^{-\beta}}$ and calculating the integral using the Gauss hypergeometric function yields \eqref{equ:thm4-1}. Then, we calculate the conditional LT of the interference from non-sensing MBSs. Since the $Q$ nearest MBSs participate in cooperative sensing, the interfering MBSs are located outside $\mathcal{B}(\mathbf{0},r_Q)$. By exploiting the rotational invariance of the HPPP, the angular position of the nearest sensing MBS can be set to zero without loss of generality. Consequently, the distance between an interfering MBS and the nearest sensing MBS is given by
	\begin{equation}
		\label{equ:Appendix H:2}
		\begin{split}
			d_m = \sqrt{r^2+r_1^2-2 r r_1 \cos(\theta)}.
		\end{split}
	\end{equation}
	Applying the PGFL of the PPP to the non-sensing MBSs yields \eqref{equ:thm4-2}. Furthermore, for the interference from SBSs in hotspot regions, we apply the PGFL of the MCP and employ the cluster-center approximation. Since the typical target is located outside the hotspot regions, the interfering hotspot centers lie outside the disk of radius $R$ centered at the target. This leads to \eqref{equ:thm4-3}. Finally, using the joint PDF of $r_1$ and $r_Q$, together with the derived conditional LTs, and averaging over the two distances yields \eqref{equ-thm4:non-hotspot region rate}. This completes the proof.
	\section{Proof of Proposition \ref{prop:non-hotspot sensing}}
	\label{app:proof 9}
	Following the approximation approach in Appendix \ref{app:proof 4}, we first consider the conditional LT of the interference from non-sensing MBSs. For $\frac{r_1}{r}$ sufficiently small, applying the second-order Taylor expansion to $g_m(d_m)$ and integrating over the angular variable yields
	\begin{equation}
		\label{equ:Appendix I:1}
		\begin{split}
			& \int_{0}^{2\pi} \int_{r_Q}^{\infty} g_m(d_m) r dr d\theta \\
			& \approx \int_{r_Q}^{\infty} \bigg(2\pi g_m(r)+\frac{\pi r_1^2}{2} \Big[\frac{g_m^{\prime}(r)}{r}+g_m^{\prime\prime}(r) \Big] \bigg) r dr \\
			& = 2\pi \int_{r_Q}^{\infty} g_m(r) r dr - \frac{\pi r_1^2 r_Q}{2} g_m^{\prime}(r_Q).
		\end{split}
	\end{equation}
	Evaluating the integral in \eqref{equ:Appendix I:1} using the substitution $t=r^{\beta}$, partial fraction decomposition, and the definitions of the Beta and incomplete Beta functions yields \eqref{equ:pro2-1}. Similarly, applying the same approximation to the interference from SBSs in hotspot regions gives
	\begin{equation}
		\label{equ:Appendix I:2}
		\begin{split}
			\int_{0}^{2\pi} \int_{R}^{\infty} g(d_m) r dr d\theta \approx 2 \pi \int_{R}^{\infty} g(r) r dr - \frac{\pi r_1^2 R}{2} g^{\prime}(R).
		\end{split}
	\end{equation}
	Substituting \eqref{equ:Appendix I:2} into \eqref{equ:thm4-3} yields \eqref{equ:pro2-2}. Finally, substituting the approximate LTs in \eqref{equ:pro2-1} and \eqref{equ:pro2-2}, together with the unchanged conditional LT of the desired echo signal power into \eqref{equ-thm4:non-hotspot region rate} yields \eqref{equ-pro2:non-hotspot region rate}. This completes the proof.
	\section{Proof of Corollary \ref{cor:non-hotspot single MBS sensing}}
	\label{app:proof 10}
	When $Q=1$, the typical target is only sensed by its nearest MBS at distance $r_1$. Consequently, the contributions from the remaining $Q-1$ cooperating sensing MBSs vanish, and the conditional LT of the desired echo signal power reduces to \eqref{equ:cor4-1}. Additionally, the interference exclusion radius for non-sensing MBSs reduces from $r_Q$ to $r_1$. Setting $r_Q=r_1$ in \eqref{equ:pro2-1} yields \eqref{equ:cor4-2}, while the approximate LT of the interference from SBSs remains unchanged. Finally, substituting \eqref{equ:cor4-1} and \eqref{equ:cor4-2} into \eqref{equ-pro2:non-hotspot region rate} and averaging over the nearest MBS distance distribution yields \eqref{equ-cor4:non-hotspot region rate}. This completes the proof.
	
	\bibliographystyle{IEEEtran}
	\bibliography{references}
\end{document}